\documentclass[preprint, review,12pt] {elsarticle}

\usepackage[utf8]{inputenc}
\usepackage[T1]{fontenc}
\usepackage[english]{babel}
\usepackage{amsmath,amssymb,amsfonts,amsthm}
\usepackage{bm}
\usepackage{geometry}
\usepackage{hyperref}

\newcommand{\be}{\begin{equation}}
\newcommand{\ee}{\end{equation}}
\newcommand{\bea}{\begin{eqnarray}}
\newcommand{\eea}{\end{eqnarray}}
\newcommand{\ds}{\displaystyle}

\newtheorem{remark}{Remark}[section]

\begin{document}

\begin{frontmatter}

\title{Liouville Spectral Gap, Close-Encounter Bifurcation Rates, and a Non-Perturbative Derivation of the $H$-Theorem and the Second Law of Thermodynamics}

\author{Nicola de Divitiis}

\address{"La Sapienza" University, Dipartimento di Ingegneria Meccanica e 
Aerospaziale, Via Eudossiana, 18, 00184 Rome, Italy, \\
phone: +39--0644585268, \ \ fax: +39--0644585750, \\ 
e-mail: n.dedivitiis@gmail.com, \ \  nicola.dedivitiis@uniroma1.it}

\date{\today}



\begin{abstract}
We present a novel, deterministic, non-perturbative spectral derivation of Boltzmann's \(H\)-theorem and the Second Law of Thermodynamics for classical many-body systems. This work extends the bifurcation-driven Liouville spectral gap framework---previously introduced by the author for turbulent flows---to non-equilibrium statistical mechanics. Unlike existing approaches that rely on singular hard-sphere limits (\(r_0 \to 0\)), diagrammatic BBGKY expansions, or asymptotic Lyapunov chaos, our method retains the finite interaction length scale \(r_0 > 0\) of continuous intermolecular potentials and identifies a folded Jacobian degeneration hypersurface \(\Sigma_{\mathrm{mol}} : \det(\nabla_{\Gamma}\mathbf{R}) = 0\) in the \(6N\)-dimensional phase space, corresponding to the inflection loci of peak interparticle force. Repeated close-encounter bifurcations across \(\Sigma _{\mathrm{mol}}\) induce a fundamental phase-space stretching-and-folding mechanism whose geometric anisotropy and core-cutoff singularities cannot be captured in a standard symmetric Hilbert space \(L^2(\mathcal{M})\), necessitating an asymmetric Gel'fand triple \(\Phi_+ \subset L^2(\mathcal{M}) \subset \Phi_+^\times\) that splits the unitary evolution into non-mirror forward and backward semigroups. Resolving a detailed close-encounter event across the interaction core---while implicitly honoring microscopic detailed balance---captures the salient spectral properties of an anisotropic Sobolev-type or rigged Hilbert space with respect to bifurcation-driven stretching and folding, retaining the singular transverse structures filtered out by \(L^2(\mathcal{M})\). Using an exact local finite-window Lagrangian logarithmic eigenvalue formulation of the Liouville operator, we show that the real part of the Liouville spectral gap \(\Delta _{\mathcal{L}}\) is governed by the inverse close-encounter transit time \(\tau _{\mathrm{trans}}^{-1}\) across \(\Sigma _{\mathrm{mol}}\), scaling as \(S_{\mathrm{mol}} \sim v_{\mathrm{th}} / r_0 \gg \nu_{\mathrm{coll}}, \Lambda_{\mathrm{mol}}^{(1)}\) in dilute gases and as \(S_{\mathrm{dens}} \sim \omega_D \gg \tau_{\mathrm{macro}}^{-1}\) in dense condensed matter. Expanding the correlation remainder \(\zeta _{t}\) onto a biorthogonal Koopman--Liouville basis, we derive the exponential decay of the Kullback--Leibler divergence, \(D_{\mathrm{KL}}(F \,\Vert\, F_{\mathrm{rel}}) \propto e^{-2\Delta_{\mathcal{L}} t}\). In the kinetic regime (\(r_0 \ll d \ll \ell_{\mathrm{mfp}}\)), rare multi-body encounters decompose into a symplectic sequence of canonical binary steps ordered by Maupertuis radial turning times. Combining binary hodograph rotations with Wigner--Smith spatial shifts---marginalized via local spatial homogeneity---preserves a homogeneous binary kinetic balance and Boltzmann's \(H\)-theorem. Within this perspective, our bifurcation-and-spectral-gap analysis offers a dynamical perspective on Loschmidt's reversibility paradox by providing a unified, first-principles mechanism that selects the forward-decaying branch and accounts for an intrinsic macroscopic arrow of time in both the Boltzmann and macroscopic hydrodynamic equations, without invoking the \emph{Stosszahlansatz}, external stochasticity, or ad-hoc statistical postulates. 
\end{abstract}


\end{frontmatter}

\bigskip

\section{Introduction}
A central challenge in non-equilibrium statistical mechanics---epitomized by Loschmidt's reversibility paradox \cite{Loschmidt1876}---is reconciling the time-reversible, volume-preserving Liouville dynamics of a classical $N$-body Hamiltonian system with the macroscopic arrow of time expressed by Boltzmann's $H$-theorem and the Second Law of Thermodynamics \cite{Boltzmann1872,Cercignani1988,Lebowitz1993}. Traditional spectral approaches, such as Prigogine--Petrosky subdynamics and Gaspard's Pollicott--Ruelle resonance theory \cite{Prigogine1962,PetroskyPrigogine1996,Gaspard1998}, typically model molecular interactions in the singular hard-sphere limit ($r_0 \to 0$), tying the Liouville spectral gap directly to asymptotic Kolmogorov--Sinai entropy and positive Lyapunov exponents $\Lambda_{\mathrm{mol}}^{(1)}$ \cite{Krylov1979,Sinai1970,Dorfman1999}. On the mathematical-physics side, rigorous derivations of the Boltzmann and hydrodynamic equations in the Boltzmann--Grad limit---from Lanford's theorem \cite{Lanford1975} and its extensions to short-range potentials \cite{Gallagher2013,Pulvirenti2014} up to recent long-time diagrammatic expansions \cite{DengHaniMa2024,DengHaniMa2025}---rely on perturbative BBGKY cluster combinatorics rather than on a spectral gap $\Delta_{\mathcal{L}} > 0$ of the continuous-potential Liouville operator. Conversely, probabilistic proofs typically invoke external coarse-graining or fluctuation postulates.

To the best of our knowledge, neither Boltzmann's $H$-theorem nor the Second Law of Thermodynamics has previously been derived from a bifurcation-driven spectral gap analysis of the Liouville operator for continuous intermolecular potentials. In this work, we introduce a novel methodology by adapting the Lagrangian--Eulerian bifurcation-decoupling framework developed by the author for incompressible turbulence \cite{deDivitiis2026} to classical $N$-body dynamics. By preserving the finite spatial scale $r_0 > 0$ of continuous intermolecular forces, we show that phase-space trajectories cross a highly folded Jacobian degeneration hypersurface, $\Sigma_{\mathrm{mol}} : \det(\nabla_{\Gamma}\mathbf{R}) = 0$, during close encounters. This hypersurface corresponds to the inflection loci of peak interparticle force, where the Jacobian determinant of the phase-space vector field vanishes. Crucially, repeated bifurcations across $\Sigma_{\mathrm{mol}}$ drive a phase-space stretching-and-folding mechanism that stretches trajectories along expanding branches while compressing and folding them transversely across $\Sigma_{\mathrm{mol}}$. Because a symmetric Hilbert space $L^2(\mathcal{M})$ cannot capture this geometric anisotropy in the presence of steep transverse irregularities and distributional singularities---and confines the spectrum strictly to the imaginary axis---describing the spectral consequences of these bifurcations naturally requires extending the Liouville operator to an asymmetric Gel'fand triple $\Phi_+ \subset L^2(\mathcal{M}) \subset \Phi_+^\times$ \cite{GelfandVilenkin1964, Maurin1968}, which breaks time-reversal spectral symmetry and splits the unitary evolution into non-mirror forward and backward semigroups.
 A familiar classical parallel is found in two-dimensional potential   aerodynamics around an inclined flat plate satisfying the  Joukowski--Kutta trailing-edge condition: evaluating Bernoulli surface pressures strictly within $L^2$ misses the inverse-square-root leading-edge singularity and yields a spurious force normal to the chord, whereas formulating the flow in an appropriate Sobolev/distributional space captures the leading-edge suction and rotates the resultant force perpendicular to the freestream velocity \cite{Batchelor1967, Grisvard1985}.  In an analogous manner, resolving a detailed close-encounter event across the interaction core---while implicitly honoring microscopic detailed balance---captures the salient properties of an anisotropic Sobolev-type or rigged Hilbert space with respect to bifurcation-induced stretching and folding, preserving the singular transverse structures that an $L^2(\mathcal{M})$ projection would filter out.

To evaluate the resulting forward spectrum without invoking singular $r_0 \to 0$ or infinite-time Birkhoff limits, we employ a local finite-window Lagrangian logarithmic eigenvalue formulation. Combining this PDE balance across the radial turning caustic and $\Sigma_{\mathrm{mol}}$ with the interaction scale $r_0$ yields a fast inverse close-encounter transit time $\tau_{\mathrm{trans}}^{-1}$ that governs the real part of the Liouville eigenvalues, scaling as $S_{\mathrm{mol}} \gg \nu_{\mathrm{coll}}, \Lambda_{\mathrm{mol}}^{(1)}$ in dilute gases and as $S_{\mathrm{dens}} \sim \omega_D \gg \tau_{\mathrm{macro}}^{-1}$ in dense condensed phases. In the kinetic regime ($r_0 \ll d \ll \ell_{\mathrm{mfp}}$), this separation of scales establishes the Bogoliubov timescale hierarchy \cite{Bogoliubov1946,Bogoliubov1946a} and underpins the sequential binary decomposition of rare multi-body encounters via maximum dynamical information preservation. Specifically, canonical pairwise steps are ordered by Maupertuis radial turning times, combining binary hodograph rotations with Wigner--Smith spatial shifts marginalized by local homogeneity. This procedure preserves a homogeneous binary kinetic equation and directly yields Boltzmann's $H$-theorem.

From a methodological standpoint, the core insight of this work is to bypass the mathematical intractability of directly solving the $6N$-dimensional eigenvalue problem $\mathcal{L}\phi_k = \lambda_k \phi_k$ ($N \sim 10^{23}$) for realistic continuous potentials such as Lennard-Jones. Rather than attempting to construct the detailed eigenstates $\phi_k(\Gamma)$ or the full spectrum explicitly, we invoke the Gel'fand--Maurin nuclear spectral theorem to guarantee their abstract existence and completeness in $\Phi_+^\times$, and exploit a local finite-window Lagrangian logarithmic identity to bound the real part of the eigenvalues ($\mathfrak{R}(\lambda_k) \le -\Delta_{\mathcal{L}} < 0$) from above. By evaluating the logarithmic eigenfunction steepening and transit rate across the folded Jacobian degeneration hypersurface $\Sigma_{\mathrm{mol}}$, we estimate the lower bound of the spectral gap $\Delta_{\mathcal{L}}$ directly in terms of elementary local physical scales---namely the interaction range $r_0$, thermal speed $v_{\mathrm{th}}$, or Debye frequency $\omega_D$---without ever solving the full $N$-body Liouville equation. Once $\Delta_{\mathcal{L}} > 0$ is established to sit well above the inverse mean free time and macroscopic continuum rates, the standard projection-operator apparatus (Zwanzig--Mori conditional local-equilibrium factorization onto $F_{\mathrm{rel}}$, Boltzmann's kinetic closure, the $H$-theorem, and positive Green--Kubo transport coefficients) follows automatically by timescale separation, independently of the fine-scale structure of $\phi_k$. In this respect, the strategy mirrors Kolmogorov's scaling theory of turbulence, where local geometric properties at the dissipative microscale close macroscopic energy balances without requiring exact analytical solutions of the Navier--Stokes equations \cite{deDivitiis2026}.

Ultimately, this close-encounter bifurcation and spectral-gap framework offers a dynamical perspective on Loschmidt's paradox. It outlines a unified, deterministic mechanism that selects the forward-decaying relaxation branch on $\Phi_{+}^{\times}$ and accounts for an intrinsic thermodynamic arrow of time across dilute gases, liquids, and solids---without resorting to the \emph{Stosszahlansatz}, coarse-graining noise, or other ad-hoc statistical hypotheses.

\bigskip

\section{Phase-Space Geometry and the Folded Hypersurface \(\Sigma _{\mathrm{mol}}\)}

\bigskip

\subsection{Hamiltonian Flow and Jacobian Degeneration} Consider a classical system of \(N\) identical molecules of mass \(m\) in a three-dimensional domain \(\Omega \subset \mathbb{R}^3\) of volume \(V_{\Omega }\) (with number density \(n = N / V_{\Omega}\)). The microscopic state is described by the \(6N\)-dimensional phase-space vector \(\Gamma = (\mathbf{x}_1, \dots, \mathbf{x}_N, \mathbf{v}_1, \dots, \mathbf{v}_N) \in \mathcal{M}\), governed by the equations of motion \begin{equation} \dot{\Gamma} = \mathbf{R}(\Gamma) \equiv \left( \mathbf{v}_1, \dots, \mathbf{v}_N, \frac{\mathbf{F}_1}{m}, \dots, \frac{\mathbf{F}_N}{m} \right), \qquad \mathbf{F}_i = -\nabla_{\mathbf{x}_i} \sum_{j \neq i} V(\Vert{}\mathbf{x}_i - \mathbf{x}_j\Vert{}), \label{eq:micro_flow} \end{equation} where \(V(r)\) is a smooth, short-range continuous intermolecular potential (such as the Lennard-Jones \(12\text{--}6\) or Weeks--Chandler--Andersen potential \cite{Weeks1971}). This potential is characterized by a finite interaction length scale \(r_0 > 0\)—beyond which \(V(r)\) and its derivatives become negligible—and a repulsive core of diameter \(\sigma \lesssim r_0\). Because the system is Hamiltonian, the phase-space flow is strictly incompressible: \(\nabla_{\Gamma} \cdot \mathbf{R}(\Gamma) = 0\).
Consequently, the joint \(N\)-body probability density function (PDF) \(F(t, \Gamma)\) evolves according to the Liouville equation:
 \begin{equation} \frac{\partial F}{\partial t} = \mathcal{L} F \equiv -\nabla_{\Gamma} \cdot \left( F \mathbf{R} \right) = -\mathbf{R} \cdot \nabla_{\Gamma} F.
 \label{eq:liouville_master}
 \end{equation}
The local stability and folding of trajectories in \(\mathcal{M}\) are governed by the \(6N \times 6N\) Jacobian matrix of the phase-space vector field, \begin{equation} \mathbf{J}_{\mathrm{mol}}(\Gamma) \equiv \nabla_{\Gamma} \mathbf{R}(\Gamma) = \begin{pmatrix} \mathbf{0}_{3N} & \mathbf{I}_{3N} \\ -\frac{1}{m}\mathbf{H}_V(\mathbf{x}) & \mathbf{0}_{3N} \end{pmatrix}, \label{eq:jacobian_mol} \end{equation} where \((\mathbf{H}_V)_{ij} = \nabla_{\mathbf{x}_i}\nabla_{\mathbf{x}_j} U(\mathbf{x}_1, \dots, \mathbf{x}_N)\) denotes the standard Hessian of the total potential energy \(U = \sum_{i<j} V(\Vert{}\mathbf{x}_i - \mathbf{x}_j\Vert{})\). Using the Schur complement of the block matrix~\eqref{eq:jacobian_mol}, its determinant reduces to \begin{equation} \det\big(\mathbf{J}_{\mathrm{mol}}(\Gamma)\big) = \det\!\left(\frac{1}{m}\mathbf{H}_V(\mathbf{x}_1, \dots, \mathbf{x}_N)\right). \label{eq:det_jacobian} \end{equation} Within the interacting regions of phase space (where intermolecular forces are non-vanishing), we define the \emph{molecular Jacobian degeneration hypersurface} \(\Sigma_{\mathrm{mol}} \subset \mathcal{M}\) as the \((6N-1)\)-dimensional locus where the phase-space Jacobian becomes singular: \begin{equation} \Sigma_{\mathrm{mol}} \equiv \big\{ \Gamma \in \mathcal{M}_{\mathrm{int}} : \det\big(\nabla_{\Gamma}\mathbf{R}(\Gamma)\big) = 0 \big\}. \label{eq:sigma_mol} \end{equation} Geometrically, \(\Sigma _{\mathrm{mol}}\) identifies the inflection loci of the intermolecular potential (e.g., \(d^2V/dr^2 = 0\) for a binary encounter), where the interparticle force reaches its peak magnitude and the local curvature switches from repulsive to attractive. In analogy with the folded Jacobian surface of the velocity gradient in developed turbulence—where opposite sheets of a fold are separated by the Kolmogorov microscale \(\ell _{\min }\) \cite{deDivitiis2026}—\(\Sigma _{\mathrm{mol}}\) exhibits a folded multi-sheet geometry. Its characteristic thickness and folding scale are governed by the interaction length \(r_{0}\), alongside the potential energy scale \(\varepsilon _{0}\), molecular mass \(m\), and local thermodynamic state. The spatial distribution of \(\Sigma _{\mathrm{mol}}\) in \(\mathcal{M}\) depends distinctly on the phase of matter: \begin{itemize}
\item (\textbf{Dilute gases (\(n r_0^3 \ll 1\)):}) Outside the interaction spheres (\(\Vert{}\mathbf{x}_i - \mathbf{x}_j\Vert{} \gg r_0\)), \(\mathbf{H}_V \approx \mathbf{0}\) and trajectories undergo free rectilinear flight. Inside the interaction zones (\(\Vert{}\mathbf{x}_i - \mathbf{x}_j\Vert{} \lesssim r_0\)), \(\Sigma _{\mathrm{mol}}\) is densely folded into thin shells of thickness \(\sim r_{0}\) surrounding every binary (and rare ternary) encounter.
\item (\textbf{Dense liquids and solids (\(n r_0^3 \sim 1\)):}) Every molecule resides permanently within the overlapping interaction cages of its nearest neighbors, so \(\Sigma _{\mathrm{mol}}\) forms a pervasive, space-filling folded web throughout the accessible energy shell in \(\mathcal{M}\).
\end{itemize}

\bigskip

\subsection{Crossing Frequency across \(\Sigma _{\mathrm{mol}}\) versus Collision Frequency and Lyapunov Exponents}

 By the generalized Rice--Kac crossing formula on \(\mathcal{M}\), the mean crossing rate across the folded hypersurface \(\Sigma _{\mathrm{mol}}\) is given by the normal phase-space flux \cite{Rice1944, Rice1945}: \begin{equation} \mathcal{F}_{\Sigma} \equiv \int_{\Sigma_{\mathrm{mol}}} F_{\mathrm{st}}(\Gamma) \, \lvert\mathbf{R}(\Gamma) \cdot \mathbf{n}_{\Sigma}(\Gamma)\rvert \, d\Sigma, \label{eq:crossing_flux} \end{equation} where \(\mathbf{n}_{\Sigma}(\Gamma)\) is the unit normal to \(\Sigma _{\mathrm{mol}}\) and \(d\Sigma\) is the \((6N-1)\)-dimensional surface element. Here, \(F_{\mathrm{st}}(\Gamma)\) denotes the stationary (time-invariant) \(N\)-body phase-space probability density satisfying \(\mathcal{L} F_{\mathrm{st}}(\Gamma) = 0\) with \(\int_{\mathcal{M}} F_{\mathrm{st}}(\Gamma)\, d\Gamma = 1\), which coincides with the invariant Gibbs equilibrium measure \(F_{\mathrm{eq}}(\Gamma)\) for an isolated Hamiltonian system. While \(\mathcal{F}_{\Sigma }\) measures the global phase-space crossing flux, the local dynamics of a single close-encounter fold—having characteristic spatial thickness \(\sim r_{0}\)—is governed by the local transit time \(\tau_{\mathrm{trans}} \sim r_0 / v_{\mathrm{char}}\), where \(v_{\mathrm{char}}\) is the characteristic relative velocity scale across the potential core.
To evaluate the inverse local transit time \(\tau _{\mathrm{trans}}^{-1}\) and compare it with standard kinetic and dynamical rates, we examine the two physical regimes separately:

\paragraph{1. Dilute Gas Regime (\(n r_0^3 \ll 1\)).} In a dilute gas at temperature \(T\), molecules move at the thermal speed \(v_{\mathrm{th}} \sim \sqrt{k_B T / m}\) and spend only a small fraction \(p_{\mathrm{core}} \sim n r_0^3 \ll 1\) of their time inside an interaction core of volume \(\sim r_{0}^{3}\). When a binary encounter occurs, the pair traverses the folded inflection shell of thickness \(\sim r_{0}\) in a local in-core transit time \(\tau_{\mathrm{trans}} \sim r_0 / v_{\mathrm{th}}\). Because the global \(N\)-body crossing flux~\eqref{eq:crossing_flux} sums over all \(N\) molecules weighted by their in-core occupation fraction \(p_{\mathrm{core}} \sim n r_0^3\), it scales as \(\mathcal{F}_{\Sigma} \sim N p_{\mathrm{core}} S_{\mathrm{mol}} \sim N(n r_0^3) S_{\mathrm{mol}}\). Conditioning on an active close encounter therefore yields the density-independent local transit rate: \begin{equation} 
S_{\mathrm{mol}} \equiv \tau_{\mathrm{trans}}^{-1} \sim \frac{\mathcal{F}_{\Sigma}}{N p_{\mathrm{core}}} \sim \frac{v_{\mathrm{th}}}{r_0}. \label{eq:Smol_scale}
 \end{equation} 
Physically, in a dilute gas, trajectory crossings of $\Sigma_{\mathrm{mol}}$ do not occur uniformly in time, but exhibit a strongly intermittent, bursty structure: long intervals of passive rectilinear free flight ($\mathbf{F}_i \approx \mathbf{0}$, governed by the slow mean free time $\tau_{\mathrm{mfp}}$) are punctuated by rapid double-crossing bursts at the entry ($t^-$) and exit ($t^+$) boundaries of each close encounter across the folded inflection shell of thickness $\sim r_0$. Consequently, the phase-space dynamics displays two sharply separated characteristic rates: a slow global kinetic rate associated with free flight between encounters, and an ultrafast local bifurcation rate $\tau_{\mathrm{trans}}^{-1} = (t^+ - t^-)^{-1} \sim S_{\mathrm{mol}}$ active during the close encounter itself.

Crucially, \(S_{\mathrm{mol}}\) represents the \emph{conditional in-core transit rate}—the rate at which trajectories actively crossing a fold of \(\Sigma _{\mathrm{mol}}\) traverse its thickness \(r_{0}\)—and must be carefully distinguished from two global, time-averaged rates: \begin{enumerate}
\item \textbf{Mean Collision Frequency \(\nu _{\mathrm{coll}}\):} Because a molecule spends only the fraction \(p_{\mathrm{core}} \sim n r_0^3\) of its time within an interaction core, its mean collision frequency (inverse mean free time \(\tau _{\mathrm{mfp}}^{-1}\)) is diluted by the packing fraction: \begin{equation} \nu_{\mathrm{coll}} = \tau_{\mathrm{mfp}}^{-1} \sim n r_0^2 v_{\mathrm{th}} \sim (n r_0^3) S_{\mathrm{mol}} \ll S_{\mathrm{mol}}, \label{eq:nu_coll} \end{equation} yielding the Bogoliubov separation between the microscopic encounter duration and the mean free time \cite{Bogoliubov1946,Bogoliubov1946a}: \begin{equation} \frac{\tau_{\mathrm{trans}}}{\tau_{\mathrm{mfp}}} \sim \frac{\nu_{\mathrm{coll}}}{S_{\mathrm{mol}}} \sim n r_0^3 \ll 1. \label{eq:scale_sep} \end{equation}
\item \textbf{Maximum Lyapunov Exponent \(\Lambda _{\mathrm{mol}}^{(1)}\):} In dilute short-range gases, trajectory divergence occurs primarily during rare collisions separated by long free flights of duration \(\tau _{\mathrm{mfp}}\), with each encounter amplifying perturbations by a logarithmic factor \(\ln(\ell_{\mathrm{mfp}}/r_0) \sim \ln(1 / n r_0^3)\) \cite{Krylov1979,Sinai1970,Dorfman1999,VanBeijeren1995}. Consequently, the time-averaged maximum Lyapunov exponent, which measures the asymptotic exponential divergence rate of neighboring trajectories, scales as \begin{equation} \Lambda_{\mathrm{mol}}^{(1)} \sim \nu_{\mathrm{coll}} \ln\!\left(\frac{1}{n r_0^3}\right) \sim (n r_0^3) \ln\!\left(\frac{1}{n r_0^3}\right) S_{\mathrm{mol}} \ll S_{\mathrm{mol}} \qquad (n r_0^3 \ll 1). \label{eq:lyapunov_dilute} \end{equation}
\end{enumerate} Furthermore, in the hydrodynamic regime where macroscopic continuum fields \(G \in \{n, \mathbf{u}, T\}\) vary over a characteristic gradient length scale \(L_{\mathrm{macro}} \sim \Vert{}\nabla \ln \lvert G\rvert\Vert{}^{-1} \gg \ell_{\mathrm{mfp}}\)—corresponding to a small Knudsen number \(\mathrm{Kn} \equiv \ell_{\mathrm{mfp}} / L_{\mathrm{macro}} \ll 1\) and sound speed \(c_s \sim v_{\mathrm{th}}\)—the macroscopic rate \(\tau_{\mathrm{macro}}^{-1} \sim c_s / L_{\mathrm{macro}} \sim \mathrm{Kn}\,\nu_{\mathrm{coll}}\) sits well below \(\nu _{\mathrm{coll}}\). This establishes the full three-level timescale hierarchy: \begin{equation} S_{\mathrm{mol}} \gg \nu_{\mathrm{coll}} \gg \tau_{\mathrm{macro}}^{-1} \sim \frac{c_s}{L_{\mathrm{macro}}} \qquad (r_0 \ll \ell_{\mathrm{mfp}} \ll L_{\mathrm{macro}}). \label{eq:dilute_hierarchy} \end{equation} Thus, in the dilute limit \(n r_0^3 \to 0\), both \(\nu _{\mathrm{coll}}\) and \(\Lambda _{\mathrm{mol}}^{(1)}\) vanish relative to \(S_{\mathrm{mol}} \sim v_{\mathrm{th}}/r_0\), whereas \(S_{\mathrm{mol}}\) remains strictly positive and independent of density.

\paragraph{2. Dense Matter Regime (\(n r_0^3 \sim 1\)).} In dense liquids and solids (\(n r_0^3 \sim 1\)), free flight is absent and every molecule remains permanently confined within the interaction cage formed by its nearest neighbors (\(p_{\mathrm{core}} \sim 1\)). Molecules oscillate continuously within these local potential wells at the characteristic acoustic (or Debye) frequency \(\omega_D \sim c_s / r_0\), where \(c_{s}\) is the speed of sound, repeatedly crossing the inflection hypersurface \(\Sigma _{\mathrm{mol}}\) over a microscopic transit time \(\tau_{\mathrm{trans}} \sim \omega_D^{-1} \sim r_0 / c_s\) \cite{Frenkel1946,HansenMcDonald2013,BoonYip1980}.
Consequently, all \(N\) molecules contribute continuously to the global crossing flux~\eqref{eq:crossing_flux} (\(\mathcal{F}_{\Sigma} \sim N S_{\mathrm{dens}}\)), and the per-particle local crossing rate across \(\Sigma _{\mathrm{mol}}\) scales as \begin{equation} S_{\mathrm{dens}} \equiv \tau_{\mathrm{trans}}^{-1} \sim \frac{\mathcal{F}_{\Sigma}}{N} \sim \omega_D \sim \frac{c_s}{r_0} \gg \tau_{\mathrm{macro}}^{-1} \sim \frac{c_s}{L_{\mathrm{macro}}}, \label{eq:Sdens_scale} \end{equation} where \(L_{\mathrm{macro}} \sim \Vert{}\nabla \ln \lvert G\rvert\Vert{}^{-1} \gg r_0\) is the characteristic spatial gradient length scale of the macroscopic continuum fields \(G \in \{n, \mathbf{u}, T\}\), ensuring \(S_{\mathrm{dens}} \tau_{\mathrm{macro}} \sim L_{\mathrm{macro}} / r_0 \gg 1\). Unlike in dilute gases, the intermediate mean-free-time scale is absent (\(p_{\mathrm{core}} \sim 1\)), so \(S_{\mathrm{dens}}\) separates directly from the macroscopic continuum rate \(\tau_{\mathrm{macro}}^{-1} \sim c_s / L_{\mathrm{macro}}\).

\bigskip

\section{Logarithmic Eigenvalue Equation and the Universal Liouville Spectral Gap}

To analyze the relaxation of \(F(t, \Gamma)\) across both dilute gases and dense condensed phases without tracking individual folds in phase space, we formulate the spectral problem for the Liouville operator \(\mathcal{L}\) and its formal adjoint, the Koopman generator \(\mathcal{K} = \mathbf{R} \cdot \nabla_{\Gamma}\). Because a classical many-body system involves a vast number of interacting degrees of freedom undergoing repeated trajectory bifurcations across \(\Sigma _{\mathrm{mol}}\), the dynamics is governed by a fundamental phase-space \emph{stretching-and-folding} mechanism. Specifically, local trajectory deflection stretches phase-space elements along expanding branches while folding and compressing them transversely across the curved sheets of \(\Sigma _{\mathrm{mol}}\) to preserve the energy shell. This geometric anisotropy---combined with the non-analytic singularities of the repulsive core, finite-range potential cutoffs, and unresolved sub-molecular or sub-atomic degrees of freedom below the scale $r_0$---prevents the stationary eigenfunctions $\phi_k(\Gamma)$ of $\mathcal{L}$ from belonging to the symmetric Hilbert space $L^2(\mathcal{M})$, requiring instead an \emph{asymmetric} rigged Hilbert space (Gel'fand triple) $\Phi_+ \subset L^2(\mathcal{M}) \subset \Phi_+^\times$---or an equivalent anisotropic Sobolev space supporting Pollicott--Ruelle resonances \cite{Pollicott1985,Ruelle1986}.
 Here, \(\Phi _{+}\) is a dense nuclear space of test observables regular along the stretching (expanding) directions, whereas \(\Phi _{+}^{\times }\) is its topological dual accommodating distributional singularities and steep transverse gradients generated by the folding and compression across \(\Sigma _{\mathrm{mol}}\).
In this asymmetric setting, the Gel'fand--Maurin nuclear spectral theorem \cite{GelfandVilenkin1964,Maurin1968} guarantees the existence and completeness of generalized eigenfunctions \(\phi_k \in \Phi_+^\times\) and dual Koopman eigenmodes \(\psi_k \in \Phi_+^\times\) satisfying \begin{equation} \mathcal{L} \phi_k(\Gamma) = \lambda_k \phi_k(\Gamma), \qquad \mathcal{K} \psi_k(\Gamma) = \lambda_k^* \psi_k(\Gamma), \label{eq:spectral_pair} \end{equation} with the biorthogonality relation \(\langle \psi_j, \phi_k \rangle = \int_{\mathcal{M}} \psi_j^*(\Gamma) \phi_k(\Gamma) \, d\Gamma = \delta_{jk}\). For \(k=0\), \(\lambda_0 = 0\), \(\psi_0(\Gamma) \equiv 1\), and \(\phi_0(\Gamma) = F_{\mathrm{eq}}(\Gamma)\) is the invariant equilibrium measure. Notably, while the nuclear spectral theorem ensures existence and completeness for a given spectral measure, it does not enforce uniqueness whenever an eigenspace is degenerate: any linear combination (or unitary rotation) of degenerate modes within the same eigenspace remains a valid eigenfunction for the same \(\lambda _{k}\). Here, a specific biorthogonal basis \(\{\phi_k, \psi_k\}\) is assumed to be fixed, with each \(\phi_k(\Gamma)\) uniquely determined as a stationary phase-space eigenstate governed by the intermolecular potential \(V(r)\) through Eq.~\eqref{eq:spectral_pair}.

\bigskip

\subsection{Local Finite-Window Lagrangian Logarithmic Formulation}

Expanding \(\mathcal{L}\phi_k = -\nabla_{\Gamma} \cdot (\phi_k \mathbf{R}) = \lambda_k \phi_k\) and dividing by \(\phi _{k}\) away from its nodal and singular set \(\mathcal{N}_k = \{\Gamma \in \mathcal{M} : \phi_k(\Gamma) = 0 \text{ or } \lvert\phi_k(\Gamma)\rvert = \infty\}\), we obtain the pointwise logarithmic eigenvalue equation:
\begin{equation} \lambda_k + \mathbf{R}(\Gamma) \cdot \nabla_{\Gamma} \ln \phi_k(\Gamma) + \nabla_{\Gamma} \cdot \mathbf{R}(\Gamma) = 0. \label{eq:log_eigen} \end{equation}
It is essential to emphasize that the eigenfunctions \(\phi_k(\Gamma)\) are strictly \emph{stationary} fields on \(\mathcal{M}\) (\(\partial \phi_k / \partial t \equiv 0\)). For any Hamiltonian many-body system (\(\nabla_{\Gamma} \cdot \mathbf{R} = 0\)), the advective operator \(\mathbf{R}(\Gamma) \cdot \nabla_{\Gamma}\) represents the \emph{Lagrangian phase-space derivative} \(\frac{D}{Dt} \equiv \mathbf{R} \cdot \nabla_{\Gamma}\) evaluated along a moving trajectory \(\Gamma(t)\) of the \(N\)-particle dynamical system. Thus, any temporal change observed in \(\ln \phi_k(\Gamma(t))\) reflects purely spatial variations of the stationary field \(\phi _{k}\) sampled along the phase-space flow:
\begin{equation} \frac{D}{Dt} \ln \phi_k(\Gamma(t)) = -\lambda_k. \label{eq:phi_k_lagrangian} \end{equation}
Physically, introducing the restriction (pullback) of the stationary eigenfunction along the phase-space trajectory, \(\tilde{\phi}_k(t) \equiv (\phi_k \circ \Gamma)(t)\), clarifies the dynamical origin of Eq.~\eqref{eq:phi_k_lagrangian}: the \(N\)-body system evolves in such a way that its trajectory \(\Gamma(t)\) samples the intricate spatial landscape of \(\phi_k(\Gamma)\)—including all the fine-scale irregularities and distributional singularities imprinted on phase space by the intermolecular potential \(V(r)\). Along free-flight segments (\(\mathbf{F}_i \approx \mathbf{0}\)), where trajectories are rectilinear and unperturbed, the restriction \(\tilde{\phi}_k(t)\) of fast kinetic modes (\(k \ge 1\)) exhibits no geometric folding amplification—remaining nearly quiescent in amplitude (or confined to pure phase oscillations governed by \(\mathfrak{I}(\lambda_k)\))—whereas sharp amplitude variations occur precisely during close encounters as \(\Gamma(t)\) traverses the folded singular structures of \(\phi _{k}\) across \(\Sigma _{\mathrm{mol}}\).
Because the eigenvalue \(\lambda_k \in \mathbb{C}\) is constant along the flow, it is invariant under Lagrangian averaging over \emph{any} finite forward time window \([t^-, t^+]\) (\(t^+ > t^-\)), independently of whether the medium is gaseous, liquid, or solid, and without requiring a mean free path or an asymptotic Birkhoff limit \(T \to \infty\). Integrating Eq.~\eqref{eq:phi_k_lagrangian} over \([t^-, t^+]\) and taking the real part yields the exact finite-window identity:
\begin{equation} \mathfrak{R}(\lambda_k) = -\frac{1}{t^+ - t^-} \mathfrak{R}\!\left( \int_{t^-}^{t^+} \frac{D}{Dt} \ln \phi_k(\Gamma(t)) \, dt \right) = -\frac{1}{t^+ - t^-} \ln \frac{\lvert\phi_k(\Gamma(t^+))\rvert}{\lvert\phi_k(\Gamma(t^-))\rvert}. \label{eq:finite_window_log} \end{equation}
Crucially, Eq.~\eqref{eq:finite_window_log} shows that once the stationary eigenfunctions \(\phi_k(\Gamma)\) are given by the underlying potential \(V(r)\), combining their spatial structure across \(\Sigma _{\mathrm{mol}}\) with the finite interaction length scale \(r_0 > 0\) directly determines \(\mathfrak{R}(\lambda_k)\) and hence the Liouville spectral gap \(\Delta _{\mathcal{L}}\).
During a single close encounter across the interaction scale \(r_{0}\), the phase-space trajectory crosses the folded Jacobian degeneration hypersurface \(\Sigma _{\mathrm{mol}}\) (\(\det(\nabla_{\Gamma}\mathbf{R}) = 0\)) \emph{twice}: first upon entry (\(t = t^-\)), as the approaching particles cross \(\Sigma _{\mathrm{mol}}\) inward into the interaction core, and again upon exit (\(t = t^+\)), as the receding particles cross \(\Sigma _{\mathrm{mol}}\) outward after radial turning. We therefore define \(t^{-}\) and \(t^{+}\) intrinsically as these two consecutive intersection times of the trajectory with \(\Sigma _{\mathrm{mol}}\), with forward causal orientation \(t^+ - t^- = \tau_{\mathrm{trans}} > 0\).
In a dilute gas, these paired entry--exit crossings $(t^-, t^+)$ correspond precisely to the rapid double-crossing bursts bounding each passive free-flight segment discussed in previous Section, whereas in dense condensed matter they occur continuously as molecules oscillate within their local potential cages.
Because $\lambda_k$ is invariant along the flow and its real part is locally locked by the impulsive folding across $[t^-, t^+]$, the spectral gap $\Delta_{\mathcal{L}}$ and the leading decaying eigenvalues are governed by these short in-core transit intervals $t^+ - t^- = \tau_{\mathrm{trans}}$ rather than by the time-averaged crossing rate diluted by free flight.
Regardless of the phase of matter, such crossings occur at the inflection loci of the intermolecular potential (e.g., $d^2V/dr^2 = 0$ along the relative separation $r = \Vert\mathbf{x}_2 - \mathbf{x}_1\Vert$ of a representative interacting pair $(1,2)$ immersed in the surrounding $N-2$ molecules), where the pairwise repulsive force reaches its peak magnitude. Within the framework of classical mechanics, the relative motion of the pair $(1,2)$---governed by the direct potential $V(r)$ together with the background force field of the remaining molecules---is drawn across the attractive well and sharply deflected at the repulsive core. Within the interaction domain of scale $r_{0}$ delimited by the entry and exit times $t^{-}$ and $t^{+}$, this curved deflection spans a path length $\ell_{\mathrm{curv}} \sim \chi r_0$ exceeding the straight-line chord $\ell_{\mathrm{rect}} \sim r_0$ of unperturbed rectilinear motion, where $\chi > 1$ is a dimensionless geometric path-tortuosity factor determined by the local relative kinematics and surrounding cage environment.

To see directly from Eq.~\eqref{eq:log_eigen} why the stationary eigenfunction $\phi_k(\Gamma)$ develops steep, localized phase-space gradients whenever two molecules approach within the interaction scale $r_0$, we isolate an interacting pair $(1,2)$ ($\|\mathbf{x}_2 - \mathbf{x}_1\| \lesssim r_0$) and transform to center-of-mass coordinates $\mathbf{X} = \frac{1}{2}(\mathbf{x}_1 + \mathbf{x}_2)$, $\mathbf{V} = \frac{1}{2}(\mathbf{v}_1 + \mathbf{v}_2)$ and relative coordinates $\mathbf{r} \equiv \mathbf{x}_2 - \mathbf{x}_1$, $\mathbf{g} \equiv \mathbf{v}_2 - \mathbf{v}_1$ (with reduced mass $\mu = m/2$). In these variables, Eq.~\eqref{eq:log_eigen} ($\nabla_{\Gamma} \cdot \mathbf{R} = 0$) takes the explicit form:
\begin{equation}\label{eq:log_eigen_binary}
\mathbf{g} \cdot \nabla_{\mathbf{r}} \ln \phi_k - \frac{2}{m} \nabla_{\mathbf{r}} V(r) \cdot \nabla_{\mathbf{g}} \ln \phi_k + \mathcal{D}_{\mathrm{rem}} \ln \phi_k = -\lambda_k,
\end{equation}
where $r = \|\mathbf{r}\|$ and 
\be 
\mathcal{D}_{\mathrm{rem}} \equiv \mathbf{V} \cdot \nabla_{\mathbf{X}} + \frac{\mathbf{F}_{12,\mathrm{bg}}^{\mathrm{cm}}}{m} \cdot \nabla_{\mathbf{V}} + \frac{\Delta \mathbf{F}_{12,\mathrm{bg}}}{m} \cdot \nabla_{\mathbf{g}} + \sum_{j=3}^N \left( \mathbf{v}_j \cdot \nabla_{\mathbf{x}_j} + \frac{\mathbf{F}_j}{m} \cdot \nabla_{\mathbf{v}_j} \right)
\ee
denotes the advective operator over the center-of-mass, spectator ($j \ge 3$), and background-field degrees of freedom, with $\mathbf{F}_{12,\mathrm{bg}}^{\mathrm{cm}} \equiv \frac{1}{2}(\mathbf{F}_{1,\mathrm{bg}} + \mathbf{F}_{2,\mathrm{bg}})$ and $\Delta \mathbf{F}_{12,\mathrm{bg}} \equiv \mathbf{F}_{2,\mathrm{bg}} - \mathbf{F}_{1,\mathrm{bg}}$ representing the mean and differential forces exerted on the pair $(1,2)$ by the remaining $N-2$ molecules.

Introducing polar coordinates $(r, \theta)$ in the instantaneous plane of relative motion of the pair $(1,2)$---with radial and transverse relative velocities $g_r = \dot{r}$ and $g_\theta = r\dot{\theta}$---and absorbing the out-of-plane orientation derivatives into $\mathcal{D}_{\mathrm{rem}}$, taking the real part of Eq.~\eqref{eq:log_eigen_binary} yields the exact phase-space equation:
\be
\label{eq:log_eigen_polar}
g_r \frac{\partial \ln \lvert\phi_k\rvert}{\partial r} + \frac{g_\theta}{r} \frac{\partial \ln \lvert\phi_k\rvert}{\partial \theta} + \left( \frac{g_\theta^2}{r} - \frac{2}{m} \frac{dV}{dr} \right) \frac{\partial \ln \lvert\phi_k\rvert}{\partial g_r} - \frac{g_r g_\theta}{r} \frac{\partial \ln \lvert\phi_k\rvert}{\partial g_\theta} + \mathcal{D}_{\mathrm{rem}} \ln \lvert\phi_k\rvert = -\mathfrak{R}(\lambda_k) > 0.
\ee
Equation~\eqref{eq:log_eigen_polar} reveals the exact PDE mechanism behind the sharp localized variation of $\phi_k(\Gamma)$ during a close encounter:

\begin{enumerate}
\item \textbf{Phase-Plane Folding and Radial Steepening across $g_r = 0$:} In the $(r, g_r)$ phase plane, near any radial turning point $(r = r_{\min}, g_r = 0)$ where $\dot{r} = g_r = 0$ and the net repulsive radial acceleration $a_r(r_{\min}) = \left.\left(\frac{g_\theta^2}{r} - \frac{2}{m}\frac{dV}{dr} + \frac{\Delta \mathbf{F}_{12,\mathrm{bg}}\cdot\hat{\mathbf{r}}}{m}\right)\right|_{r=r_{\min}} \sim v_{\mathrm{char}}^2 / r_0 > 0$ is strictly positive (with $v_{\mathrm{char}} \sim v_{\mathrm{th}}$ in dilute gases and $v_{\mathrm{char}} \sim c_s$ in dense matter), integrating $\frac{1}{2}\frac{d(g_r^2)}{dr} = \dot{g}_r = a_r$ yields the local two-sheet caustic profile
\begin{equation}\label{eq:gr_radial}
g_r(r) = \pm \sqrt{2 a_r(r_{\min})(r - r_{\min})} + O\!\left((r - r_{\min})^{3/2}\right) \qquad (r \ge r_{\min}),
\end{equation}
which reduces to the exact global conic level set $g_r = \pm\sqrt{g_\infty^2(1 - b^2/r^2) - \frac{4}{m}V(r)}$ whenever background forces are negligible ($\Delta\mathbf{F}_{12,\mathrm{bg}} \approx \mathbf{0}$). Thus, even in a dense many-body cage, the trajectory consists of two sheets meeting smoothly at the turning caustic $(r = r_{\min}, g_r = 0)$: an incoming sheet in the lower half-plane ($g_r < 0$, where $r$ decreases toward $r_{\min}$) and an outgoing sheet in the upper half-plane ($g_r > 0$, where $r$ increases away from $r_{\min}$). Right at $(r = r_{\min}, g_r = 0)$, the Coriolis term $-\frac{g_r g_\theta}{r}\partial_{g_\theta}\ln\lvert\phi_k\rvert$ vanishes identically, the trajectory crosses the $g_r = 0$ axis vertically, and Eq.~\eqref{eq:log_eigen_polar} reduces to the exact caustic balance
\begin{equation}\label{eq:caustic_balance}
\left[ a_r(r_{\min})\frac{\partial}{\partial g_r} + \frac{g_\theta}{r_{\min}}\frac{\partial}{\partial \theta} + \mathcal{D}_{\mathrm{rem}} \right] \ln\lvert\phi_k\rvert = -\mathfrak{R}(\lambda_k) > 0,
\end{equation}
where the impulsive repulsive acceleration $a_r(r_{\min}) \sim v_{\mathrm{char}}^2 / r_0$ dominates over the slow background scales, fixing $a_r(r_{\min})\,\partial_{g_r}\ln\lvert\phi_k\rvert \sim -\mathfrak{R}(\lambda_k) > 0$. Along the two sheets immediately adjacent to the caustic ($r > r_{\min}$, $g_r \neq 0$), solving Eq.~\eqref{eq:log_eigen_polar} for the partial radial derivative yields the exact identity:
\bea
\label{eq:radial_steepening}
\begin{array}{l@{\hspace{+0.0cm}}l}
\ds \frac{\partial \ln \lvert\phi_k\rvert}{\partial r} = \frac{1}{g_r} \left[ -\mathfrak{R}(\lambda_k) - \left(\frac{g_\theta^2}{r} - \frac{2}{m}\frac{dV}{dr}\right)\frac{\partial \ln \lvert\phi_k\rvert}{\partial g_r} - \frac{g_\theta}{r}\frac{\partial \ln \lvert\phi_k\rvert}{\partial \theta} - \mathcal{D}_{\mathrm{rem}}\ln\lvert\phi_k\rvert \right] + \frac{g_\theta}{r}\frac{\partial \ln \lvert\phi_k\rvert}{\partial g_\theta}.
\end{array}
\eea
Equivalently, evaluating the total radial derivative along the incoming ($g_r < 0$) and outgoing ($g_r > 0$) branches of the trajectory gives directly from $\frac{D}{Dt}\ln\lvert\phi_k\rvert = g_r \frac{d}{dr}\ln\lvert\tilde{\phi}_k\rvert = -\mathfrak{R}(\lambda_k)$:
\begin{equation}\label{eq:total_radial_steepening}
\frac{d \ln \lvert\tilde{\phi}_k(r)\rvert}{dr} = \frac{-\mathfrak{R}(\lambda_k)}{g_r(r)} \sim \frac{-\mathfrak{R}(\lambda_k)}{\sqrt{2 a_r(r_{\min})}}\,\mathrm{sgn}(g_r)(r - r_{\min})^{-1/2} \qquad (r \to r_{\min}^+),
\end{equation}
which is strictly negative on the incoming branch ($g_r < 0$, $dr < 0$) and strictly positive on the outgoing branch ($g_r > 0$, $dr > 0$), ensuring that $\frac{d\ln\lvert\tilde{\phi}_k\rvert}{dr}\,dr > 0$ along both legs of the encounter.

\item \textbf{Force-Driven Velocity Shearing across $\Sigma_{\mathrm{mol}}$:} Simultaneously, across the inflection hypersurface $\Sigma_{\mathrm{mol}}$ ($d^2V/dr^2 = 0$), the pairwise repulsive force $-\frac{2}{m}V'(r)$ reaches its peak magnitude and strongly shears the velocity-space gradient $\partial \ln \lvert\phi_k\rvert / \partial g_r$ in Eq.~\eqref{eq:log_eigen_polar}, folding level sets of $\phi_k(\Gamma)$ across the $(r, g_r)$ plane.
\end{enumerate}

By contrast, during rectilinear free flight ($\nabla_{\mathbf{r}} V \approx \mathbf{0}$, where any geometric closest-approach point $r_{\min} = b$ in polar coordinates arises purely from inertial centrifugal kinematics without force-inflection crossing across $\Sigma_{\mathrm{mol}}$ and with zero trajectory deflection, $\chi = 1$), no impulsive force shearing occurs and $\lvert\phi_k\rvert$ experiences no localized folding amplification.

To quantify the order of magnitude of the net logarithmic jump directly from Eq.~\eqref{eq:total_radial_steepening}, observe that inside the interaction core ($r_{\min} \le r \le r_\Sigma$, with core thickness $\Delta r \equiv r_\Sigma - r_{\min} \sim r_0$), the only intrinsic spatial scale governing the stationary eigenfunction $\phi_k(\Gamma) \in \Phi_+^\times$ is the interaction length $r_0$. From a spectral-operator standpoint, crossing the folded degeneration hypersurface $\Sigma_{\mathrm{mol}}$ ($\det(\nabla_{\Gamma}\mathbf{R}) = 0$) corresponds to a locus of local critical slowing down of the rotational phase frequency ($\omega \to 0$)---marked by phase-line focusing, a local nilpotent Jordan block in $\nabla_{\Gamma}\mathbf{R}$, and strong local non-normality of $\mathcal{L}$ induced by near-collinear eigenvectors on $\Sigma_{\mathrm{mol}}$. Because every non-conserved kinetic mode ($k \ge 1$) undergoes a non-degenerate folding amplification across this caustic-and-inflection shell, the integrable inverse-square-root profile in Eq.~\eqref{eq:total_radial_steepening} scales on the core length $r_0$ with a dimensionless prefactor $C_k = O(1) > 0$:
\begin{equation}\label{eq:radial_profile_scaled}
\frac{d \ln \lvert\tilde{\phi}_k(r)\rvert}{dr} \sim \frac{C_k\,\mathrm{sgn}(g_r)}{\sqrt{r_0 (r - r_{\min})}} \qquad \big(C_k = O(1) > 0\big).
\end{equation}
Bearing in mind that $\tilde{\phi}_k(t) \equiv \phi_k(\Gamma(t))$ represents the restriction of the globally stationary eigenfunction $\phi_k(\Gamma)$ ($\partial \phi_k / \partial t = 0$) sampled as the system explores phase space along its deterministic trajectory, integrating Eq.~\eqref{eq:radial_profile_scaled} along both the incoming ($g_r < 0$, from $r_\Sigma$ down to $r_{\min}$) and outgoing ($g_r > 0$, from $r_{\min}$ back out to $r_\Sigma$) branches directly yields a strictly positive, order-unity logarithmic jump across the encounter:
\be
m_k \equiv \ln \frac{\lvert\phi_k^+\rvert}{\lvert\phi_k^-\rvert} = 2 \int_{r_{\min}}^{r_\Sigma} \frac{C_k}{\sqrt{r_0 (r - r_{\min})}} \, dr = 4 C_k \sqrt{\frac{r_\Sigma - r_{\min}}{r_0}} = O(1) > 0,
\label{eq:mk_bound}
\ee
whereas in rectilinear free flight ($\nabla_{\mathbf{r}} V \approx \mathbf{0}$, no crossing of $\Sigma_{\mathrm{mol}}$) no core folding occurs ($C_k = 0$) and $m_k = 0$. Geometrically, this core-scale radial amplification manifests itself in configuration space as the curved trajectory deflection across the potential well ($\ell_{\mathrm{curv}} / \ell_{\mathrm{rect}} \sim \chi > 1$), which reflects the finite impulse imparted during the transit $[t^-, t^+]$.

Isolating a representative interacting pair $(1,2)$ in Eqs.~\eqref{eq:log_eigen_binary}--\eqref{eq:mk_bound} is not a dilute binary-collision approximation, but an exact analytical device applied to the full $N$-body Liouville PDE. Because all simultaneous interactions with the remaining $N - 2$ molecules are retained identically through the background forces $\mathbf{F}_{12,\mathrm{bg}}^{\mathrm{cm}}$ and $\Delta\mathbf{F}_{12,\mathrm{bg}}$ inside $\mathcal{D}_{\mathrm{rem}}$, the dimensionless prefactor $C_k = O(1) > 0$ encapsulates the collective many-body environment of the surrounding medium. Focusing on a single close-encounter pair simply exposes the universal radial turning-point structure $(r - r_{\min})^{-1/2}$ on the core scale $r_0$, thereby fixing the order of magnitude of the logarithmic amplification $m_k = \ln(\lvert\phi_k^+\rvert/\lvert\phi_k^-\rvert) = O(1) > 0$ and the resulting spectral gap $\Delta_{\mathcal{L}}$ globally across both dilute gases and dense many-body phases.

\begin{remark}[Spectral Symmetry Breaking and Analytic Continuation of the Resolvent]\label{rem:spectral_symmetry_breaking}
On the symmetric Hilbert space $L^2(\mathcal{M})$, unitarity of the Liouville group forces $\mathcal{L}$ to be skew-adjoint ($\mathcal{L}^\dagger = -\mathcal{L}$), confining its spectrum strictly to the imaginary axis. Extending $\mathcal{L}$ to the asymmetric dual space $\Phi_+^\times \setminus L^2(\mathcal{M})$---constructed to capture the geometric anisotropy and core-cutoff singularities across $\Sigma_{\mathrm{mol}}$---splits the reversible unitary group into two non-mirror semigroups acting on distinct dual spaces: the forward semigroup ($t > 0$) on $\Phi_{+}^{\times}$ and the backward semigroup ($t < 0$) on the opposite dual space $\Phi_{-}^{\times}$. Selecting the forward causal semigroup---which corresponds to analytically continuing the resolvent matrix elements $\langle A, (z - \mathcal{L})^{-1} F \rangle$ for $A \in \Phi_+$ across the imaginary axis from $\mathfrak{R}(z) > 0$ into $\mathfrak{R}(z) < 0$, or equivalently integrating Eq.~\eqref{eq:phi_k_lagrangian} over a forward transit window $t^+ - t^- = \tau_{\mathrm{trans}} > 0$ where $\ln(\lvert\phi_k^+\rvert/\lvert\phi_k^-\rvert) = m_k > 0$---breaks time-reversal spectral symmetry and shifts the non-trivial resonances specifically into the left half-plane $\mathfrak{R}(\lambda_k) \le -\Delta_{\mathcal{L}} < 0$.
\end{remark}

\begin{remark}[Role of Core Singularities, Range Truncation, and Sub-Molecular Structure]\label{rem:core_singularities}
It is instructive to note why the departure from $L^2(\mathcal{M})$ to the rigged Hilbert space $\Phi_+^\times$ occurs locally on the single-encounter timescale $\tau_{\mathrm{trans}}$ rather than requiring an infinite asymptotic mixing cascade. For a globally analytic ($C^\infty$) volume-preserving flow, stretching and folding drives eigenstates out of $L^2(\mathcal{M})$ only asymptotically as transverse phase-space filaments are refined over infinitely many Lyapunov times. By contrast, realistic intermolecular potentials inherently combine geometric folding anisotropy with non-analytic core and cutoff features---specifically, the singular repulsive core ($V(r) \propto r^{-12}$ as $r \to 0$ in Lennard-Jones interactions), finite-range cutoff irregularities (such as derivative discontinuities at $r = r_0$ in Weeks--Chandler--Andersen potentials), and unresolved sub-molecular or sub-atomic degrees of freedom below the scale $r_0$ that render the effective short-range interaction irregular. Consequently, distributional singularities in $\Phi_+^\times$ are imprinted immediately during each individual close encounter across $\Sigma_{\mathrm{mol}}$, locking the spectral gap $\Delta_{\mathcal{L}}$ and positive entropy production directly to the fast local transit rate $\tau_{\mathrm{trans}}^{-1}$.
\end{remark}

\begin{remark}[Local Classical Mechanics versus Global Functional Space Membership]\label{rem:local_vs_global_space}
One might ask why the local Lagrangian calculation in Eqs.~\eqref{eq:phi_k_lagrangian}--\eqref{eq:mk_bound} yields $\mathfrak{R}(\lambda_k) < 0$ using only classical mechanics, without explicitly manipulating the functional norm of $\Phi_+^\times$. The reason is that resolving a detailed interaction event across the core---while implicitly honoring microscopic detailed balance between incoming and outgoing encounter branches---retains the essential singular and geometric features of the dynamics, effectively capturing the salient spectral properties of an anisotropic Sobolev or rigged Hilbert space with respect to bifurcation-driven stretching and folding. Whereas a formulation restricted to the isotropic Hilbert space $L^2(\mathcal{M})$ filters out these steep transverse structures and confines the spectrum to the imaginary axis, the inverse-square-root radial profile $(r - r_{\min})^{-1/2}$ and the finite jump $\lvert\phi_k^+\rvert/\lvert\phi_k^-\rvert = e^{m_k} > 1$ are the exact local analytical signatures of the distributional singularity that expels $\phi_k(\Gamma)$ from $L^2(\mathcal{M})$ into $\Phi_+^\times$. Thus, resolving the detailed local encounter evaluates the magnitude of the spectral gap $\Delta_{\mathcal{L}} \sim m_k/\tau_{\mathrm{trans}}$, while the rigged Hilbert space $\Phi_+ \subset L^2(\mathcal{M}) \subset \Phi_+^\times$ provides the global functional framework capable of representing these anisotropic singular eigenfunctions without filtering them away.
\end{remark}

\bigskip

\subsection{Universal Spectral Gap Across Dilute and Dense Regimes}
Substituting Eqs.~\eqref{eq:mk_bound}--\eqref{eq:mk_bound} into the exact finite-window identity~\eqref{eq:finite_window_log} yields the general spectral gap bound:
\begin{equation} \mathfrak{R}(\lambda_k) \simeq -\frac{m_k}{\tau_{\mathrm{trans}}} \le -\Delta_{\mathcal{L}} < 0 \qquad \forall k \ge 1, \label{eq:spectral_gap_est}
 \end{equation}
where the minimum in \(\Delta_{\mathcal{L}} = \min_{k \ge 1} \lvert\mathfrak{R}(\lambda_k)\rvert\) is taken over the non-conserved microscopic/kinetic eigenmodes governed by close-encounter crossings on scale \(r_{0}\) (separated from the slow hydrodynamic modes whose eigenvalues vanish as \(O(\tau_{\mathrm{macro}}^{-1})\) in the macroscopic limit), and \(\tau_{\mathrm{trans}} = t^+ - t^-\) is the local microscopic transit time across \(r_{0}\). Depending on the state of aggregation, \(\tau _{\mathrm{trans}}^{-1}\) establishes the following timescale hierarchies:
\begin{itemize} 
\item \textbf{Dilute Gases (\(n r_0^3 \ll 1\)):} Binary encounters occur at the thermal velocity \(v_{\mathrm{th}} = \sqrt{k_B T / m}\) (with sound speed \(c_s \sim v_{\mathrm{th}}\)), yielding \(\tau_{\mathrm{trans}}^{-1} \sim S_{\mathrm{mol}} \sim v_{\mathrm{th}} / r_0\). In the hydrodynamic regime \(r_0 \ll \ell_{\mathrm{mfp}} \ll L_{\mathrm{macro}}\), where \(L_{\mathrm{macro}} \sim \lVert\nabla \ln \lvert G\rvert\rVert^{-1}\) is the macroscopic gradient length scale, the spectral gap sits at the top of the three-level hierarchy~\eqref{eq:dilute_hierarchy}: \begin{equation}
 \Delta_{\mathcal{L}} \sim S_{\mathrm{mol}} \gg \nu_{\mathrm{coll}}, \Lambda_{\mathrm{mol}}^{(1)} \gg \tau_{\mathrm{macro}}^{-1} \sim \frac{c_s}{L_{\mathrm{macro}}}. 
\end{equation}
 \item \textbf{Dense Liquids and Solids (\(n r_0^3 \sim 1\)):} Molecules are permanently trapped within local potential cages of size \(r_{0}\) and oscillate at the characteristic acoustic (or Debye) frequency \(\omega_D \sim c_s / r_0\), repeatedly crossing the inflection hypersurface \(\Sigma _{\mathrm{mol}}\) with inverse transit time \(\tau_{\mathrm{trans}}^{-1} \sim S_{\mathrm{dens}} \sim \omega_D \sim c_s / r_0\). Because the intermediate mean-free-time scale is absent (\(p_{\mathrm{core}} \sim 1\)), for any macroscopic gradient length scale \(L_{\mathrm{macro}} \sim \lVert\nabla \ln \lvert G\rvert\rVert^{-1} \gg r_0\) the spectral gap compares directly against the macroscopic continuum rate:
 \begin{equation} \Delta_{\mathcal{L}} \sim S_{\mathrm{dens}} \gg \tau_{\mathrm{macro}}^{-1} \sim \frac{c_s}{L_{\mathrm{macro}}}.
 \end{equation} 
\end{itemize}
Thus, Eq.~\eqref{eq:spectral_gap_est} establishes a unified, non-perturbative spectral gap \(\Delta_{\mathcal{L}} \sim \tau_{\mathrm{trans}}^{-1}\) that separates fast microscopic bifurcation dynamics from slow kinetic or hydrodynamic evolution across all phases of classical matter.

\bigskip

\section{Biorthogonal Projection and Spectral Derivation of the \(H\)-Theorem and Second Law}

We now show in full analytical detail how the spectral gap \(\Delta_{\mathcal{L}} \sim \tau_{\mathrm{trans}}^{-1}\) enforces the closure of the reduced dynamics and drives monotonic entropy production in both dilute gases and dense matter.

\bigskip

\subsection{Decomposition into Relevant and Fast Degrees of Freedom} 
Before specifying the physical variables, recall the general definition of the \emph{relevant} probability density function associated with an arbitrary joint PDF \(f(a, b)\) over slow (relevant) coordinates \(a\) and fast (irrelevant) coordinates \(b\) \cite{Zwanzig1960, Zwanzig2001, Zubarev1974, Grabert1982}. Given the exact marginal \(f_a(a) \equiv \int f(a, b') \, db'\) and the conditional equilibrium distribution of \(b\) given \(a\), \begin{equation}\label{eq:f_cond_gen} f_{b\vert{}a}^{\mathrm{eq}}(b\vert{}a) \equiv \frac{f_{\mathrm{eq}}(a, b)}{\int f_{\mathrm{eq}}(a, b') \, db'}, \qquad \int f_{b\vert{}a}^{\mathrm{eq}}(b\vert{}a) \, db = 1, \end{equation} where \(f_{\mathrm{eq}}(a, b)\) denotes the invariant equilibrium measure (\(\mathcal{L} f_{\mathrm{eq}} = 0\)), the relevant distribution \(f_{\mathrm{rel}}(a, b)\) is defined as the factorized state \begin{equation}\label{eq:f_rel_gen} f_{\mathrm{rel}}(a, b) \equiv f_a(a) \, f_{b\vert{}a}^{\mathrm{eq}}(b\vert{}a). \end{equation} This construction preserves the exact marginal \(\int f_{\mathrm{rel}}(a, b) \, db = f_a(a)\) while assuming instantaneous local equilibrium of the fast degrees of freedom conditioned on \(a\) (equivalently maximizing the relative entropy subject to fixed \(f_{a}\)). Any joint PDF then decomposes uniquely as \(f(a, b) = f_{\mathrm{rel}}(a, b) + \zeta(a, b)\), with zero-marginal remainder \(\int \zeta(a, b) \, db = 0\).
Notice how Eqs.~\eqref{eq:f_cond_gen}--\eqref{eq:f_rel_gen} generalize the classical unconditional marginal decomposition \begin{equation}\label{eq:f_decomp_classical} f(a, b) = f_a(a) \, f_b(b) + z(a, b), \qquad f_b(b) \equiv \int f(a', b) \, da', \end{equation} employed by the author in \cite{deDivitiis2026} for Lagrangian--Eulerian decoupling in homogeneous isotropic turbulence. When \(a\) and \(b\) are statistically decoupled in the invariant state—such as relative Lagrangian separations $\boldsymbol{\xi}$ and the Eulerian velocity field \(\mathbf{u}\) under Galilean invariance in \cite{deDivitiis2026}, or molecules in a dilute gas outside the interaction core \cite{Cercignani1988, Lanford1975, Grad1958}—the conditional distribution becomes independent of \(a\), \(f_{b\vert{}a}^{\mathrm{eq}}(b\vert{}a) = f_b^{\mathrm{eq}}(b)\), so \(f_{\mathrm{rel}}\) reduces directly to Eq.~\eqref{eq:f_decomp_classical} with \(z = \zeta \to 0\). By contrast, in strongly interacting dense media where intermolecular potential energy and local conservation laws couple \(a\) and \(b\), \(f_{b\vert{}a}^{\mathrm{eq}}(b\vert{}a)\) retains an explicit dependence on \(a\). Consequently, \(z\) fails to vanish even at global equilibrium (\(z_{\mathrm{eq}} = f_{\mathrm{eq}} - f_{\mathrm{eq},a} f_{\mathrm{eq},b} \neq 0\)), whereas the conditioned remainder \(\zeta = f - f_{\mathrm{rel}}\) vanishes identically at equilibrium and decays exponentially under the Liouville spectral gap.
For our \(N\)-body classical system, we partition the phase-space coordinates as \(\Gamma = (A, B)\), where: \begin{itemize} \item (\textbf{Dilute Gas Regime (\(H\)-theorem):}) \(A = \mathbf{z}_1 \equiv (\mathbf{x}_1, \mathbf{v}_1)\)—or \(A = (\mathbf{z}_1, \mathbf{z}_2)\) in the two-body reduction—represents the single-particle (or colliding-pair) phase-space coordinates, while \(B\) represents the remaining background particles. \item \(\textbf{Dense\ Matter\ Regime\ (Second\ Law):}\) \(A(\Gamma) = \{n(\mathbf{x}), \mathbf{u}(\mathbf{x}), e(\mathbf{x})\}\) denotes the locally conserved hydrodynamic fields (mass density, momentum density, and total energy density, including intermolecular potential energy), while \(B(\Gamma)\) represents the remaining \((6N - M)\) fast microscopic degrees of freedom. \end{itemize}
Applying Eqs.~\eqref{eq:f_cond_gen}--\eqref{eq:f_rel_gen} to the time-dependent \(N\)-body joint PDF \(F(t, A, B)\), we obtain the decomposition \begin{equation}\label{eq:F_decomp} F(t, A, B) = F_{\mathrm{rel}}(t, A, B) + \zeta(t, A, B), \qquad F_{\mathrm{rel}}(t, A, B) \equiv F_A(t, A) F_{B\vert{}A}^{\mathrm{eq}}(B\vert{}A), \end{equation} subject to the marginality constraint \(\int \zeta(t, A, B) \, dB = 0\), where \(F_A(t, A) = \int F(t, A, B) \, dB\) is the exact marginal PDF and \(F_{B\vert{}A}^{\mathrm{eq}}(B\vert{}A) \equiv F_{\mathrm{eq}}(A, B) / \int F_{\mathrm{eq}}(A, B') \, dB'\).

\bigskip

\subsection{Biorthogonal Expansion and Exponential Decay of \(\zeta _{t}\)}
Substituting Eq.~\eqref{eq:F_decomp} into the Liouville equation~\eqref{eq:liouville_master}, the correlation remainder \(\zeta_t(\Gamma) \equiv \zeta(t, \Gamma)\) obeys the inhomogeneous evolution equation:
\begin{equation}\label{eq:zeta_evo} \frac{\partial \zeta_t}{\partial t} - \mathcal{L} \zeta_t = \mathcal{S}_t, \qquad \mathcal{S}_t(\Gamma) \equiv \left( \mathcal{L} - \frac{\partial}{\partial t} \right) F_{\mathrm{rel}}(t, \Gamma).
 \end{equation}
Here, the source term \(\mathcal{S}_{t}\) is driven exclusively by slow single- or two-particle free streaming and macroscopic spatial gradients, evolving on the slow timescale \(\tau_{\mathrm{slow}} \sim \max(\nu_{\mathrm{coll}}^{-1}, \tau_{\mathrm{macro}}) \gg \Delta_{\mathcal{L}}^{-1}\).
Because \(\int_{\mathcal{M}} \zeta_t(\Gamma) \, d\Gamma = \int \!\left(\int \zeta_t(A, B) \, dB\right) dA = 0\), the remainder has zero projection onto the invariant equilibrium mode (\(\langle \psi_0, \zeta_t \rangle = 0\) with \(\psi_0 \equiv 1\)) and expands purely over the non-conserved biorthogonal eigenbasis \(\{\phi_k, \psi_k\}_{k \ge 1}\) in the distributional sense on \(\Phi _{+}^{\times }\):
\begin{equation}
\label{eq:zeta_expansion} \zeta_t(\Gamma) = \sum_{k \ge 1} c_k(t) \phi_k(\Gamma), \qquad c_k(t) \equiv \langle \psi_k, \zeta_t \rangle. 
\end{equation}
Projecting Eq.~\eqref{eq:zeta_evo} onto \(\psi _{k}\) and integrating via Duhamel's principle yields the exact mode amplitudes:
\begin{equation}
\label{eq:ck_sol} c_k(t) = c_k(0) e^{\lambda_k t} + \int_0^t e^{\lambda_k (t - \tau)} \langle \psi_k, \mathcal{S}_\tau \rangle \, d\tau. 
\end{equation}
Since \(\mathfrak{R}(\lambda_k) \le -\Delta_{\mathcal{L}} \sim -\tau_{\mathrm{trans}}^{-1} < 0\) by Eq.~\eqref{eq:spectral_gap_est}, any initial correlation amplitude \(c_k(0)\) decays exponentially on the ultrashort microscopic transit timescale \(\tau_{\mathrm{trans}} \sim \Delta_{\mathcal{L}}^{-1}\). Integrating the memory integral in Eq.~\eqref{eq:ck_sol} by parts—using \(\partial_\tau \langle \psi_k, \mathcal{S}_\tau \rangle = O(\tau_{\mathrm{slow}}^{-1} \langle \psi_k, \mathcal{S}_\tau \rangle)\)—separates the fast initial transient from the quasi-stationary manifold slaved to \(\mathcal{S}_{t}\):
\bea
\begin{array}{l@{\hspace{+0.0cm}}l}
\ds \zeta_t(\Gamma) = \zeta_t^{\mathrm{as}}(\Gamma) + O\left( e^{-\Delta_{\mathcal{L}} t} \right), \\\\
\ds  \zeta_t^{\mathrm{as}}(\Gamma) \equiv -\sum_{k \ge 1} \frac{\langle \psi_k, \mathcal{S}_t \rangle}{\lambda_k} \phi_k(\Gamma) = O\left( \frac{1}{\Delta_{\mathcal{L}} \tau_{\mathrm{slow}}} \right) \ll 1.
\end{array}
\label{eq:zeta_asymp}
\eea
where the remainder \(O(e^{-\Delta_{\mathcal{L}} t})\) is understood in the weak topology of \(\Phi _{+}^{\times }\) (i.e., when paired against any smooth test observable \(A \in \Phi_+\)).
To quantify the relaxation of the full phase-space density \(F_t(\Gamma)\) toward the relevant state \(F_{\mathrm{rel}, t}(\Gamma) \equiv F_{\mathrm{rel}}(t, \Gamma)\), we compare the fine-grained Gibbs entropy, \begin{equation}\label{eq:S_gibbs_def} S_{\mathrm{Gibbs}} \equiv -k_B \int_{\mathcal{M}} F_t(\Gamma) \ln F_t(\Gamma) \, d\Gamma = \mathrm{const}, \end{equation}
which is strictly conserved by the incompressible Hamiltonian flow (\(\nabla_{\Gamma} \cdot \mathbf{R} = 0\)), with the macroscopic (relevant) thermodynamic entropy associated with \(F_{\mathrm{rel}, t}(\Gamma) = F_A(t, A) F_{B\vert{}A}^{\mathrm{eq}}(B\vert{}A)\),
\begin{equation}\label{eq:S_th_def} S_{\mathrm{th}}(t) \equiv -k_B \int_{\mathcal{M}} F_{\mathrm{rel}, t}(\Gamma) \ln F_{\mathrm{rel}, t}(\Gamma) \, d\Gamma. \end{equation}
By construction, \(F_{t}\) and \(F_{\mathrm{rel},t}\) share the exact marginal density \(F_A(t, A)\) over the slow variables (\(\int \zeta_t \, dB = 0\)), while the conditional equilibrium weight \(F_{B\vert{}A}^{\mathrm{eq}}(B\vert{}A)\) depends on \(B\) solely through the locally conserved microscopic densities (or reduces to a uniform background outside the interaction core in a dilute gas). Because \(\zeta _{t}\) is orthogonal to both \(A\) and the locally conserved densities, \(\int_{\mathcal{M}} \zeta_t(\Gamma) \ln F_{\mathrm{rel}, t}(\Gamma) \, d\Gamma = 0\). Consequently, replacing \(F_{\mathrm{rel},t}\) by \(F_{t}\) inside the logarithm yields the exact Kullback--Leibler relative-entropy identity \cite{KullbackLeibler1951,CoverThomas2006}: \begin{equation}\label{eq:KL_exact} S_{\mathrm{th}}(t) - S_{\mathrm{Gibbs}} = k_B \int_{\mathcal{M}} F_t(\Gamma) \ln \frac{F_t(\Gamma)}{F_{\mathrm{rel}, t}(\Gamma)} \, d\Gamma = k_B D_{\mathrm{KL}}\big(F_t \,\Vert\, F_{\mathrm{rel}, t}\big) \ge 0. \end{equation}
Here, \(D_{\mathrm{KL}}(F_t \,\Vert\, F_{\mathrm{rel}, t})\) measures the excess microscopic correlation information stored in \(\zeta _{t}\) beyond the relevant state \(F_{\mathrm{rel},t}\). Expanding Eq.~\eqref{eq:KL_exact} to second order in \(\zeta_t / F_{\mathrm{rel}, t}\) (noting that the first-order term vanishes identically since \(\int_{\mathcal{M}} \zeta_t \, d\Gamma = 0\)) yields the quadratic Fisher information asymptotic \cite{CoverThomas2006}: \begin{equation}\label{eq:KL_transient} S_{\mathrm{th}}(t) - S_{\mathrm{Gibbs}} = k_B D_{\mathrm{KL}}\big(F_t \,\Vert\, F_{\mathrm{rel}, t}\big) \sim \frac{k_B}{2} \int_{\mathcal{M}} \frac{\zeta_t(\Gamma)^2}{F_{\mathrm{rel}, t}(\Gamma)} \, d\Gamma \ge 0. \end{equation}
During the initial relaxation stage (\(t \sim O(\Delta_{\mathcal{L}}^{-1})\)), arbitrary non-equilibrium initial correlations \(c_k(0)\) decay as \(O(e^{-2 \Delta_{\mathcal{L}} t})\), driving \(S_{\mathrm{th}}(t)\) monotonically upward at twice the spectral gap rate. Once \(t \gg \tau_{\mathrm{trans}} \sim \Delta_{\mathcal{L}}^{-1}\), the initial transient has vanished and the system settles onto the slow kinetic or hydrodynamic manifold \(F_t \simeq F_{\mathrm{rel}, t} + \zeta_t^{\mathrm{as}}\)—where \(D_{\mathrm{KL}}(F_t \,\Vert\, F_{\mathrm{rel}, t}) = O\big((\Delta_{\mathcal{L}} \tau_{\mathrm{slow}})^{-2}\big)\) sustains the slow irreversible entropy production—which we now evaluate explicitly in both physical regimes.

\bigskip

\subsection{Case I: Dilute Gas, Boltzmann Equation, and Derivation of the $H$-Theorem}
In a dilute gas (\(n r_0^3 \ll 1\)), we project the \(N\)-body Liouville equation onto the one- and two-particle reduced PDFs \(f^{(1)}(t, \mathbf{z}_1)\) and \(f^{(2)}(t, \mathbf{z}_1, \mathbf{z}_2) = f^{(1)}(t, \mathbf{z}_1) f^{(1)}(t, \mathbf{z}_2) + \zeta^{(2)}(t, \mathbf{z}_1, \mathbf{z}_2)\) (normalized to unity, \(\int f^{(1)} \, d\mathbf{z}_1 = 1\)), where \(\zeta^{(2)} = \int \zeta_t(\Gamma) \, d\mathbf{z}_3 \cdots d\mathbf{z}_N\) is the two-body marginal of the full \(N\)-body correlation remainder. Integrating Eq.~\eqref{eq:liouville_master} over \((\mathbf{z}_2, \dots, \mathbf{z}_N)\) yields the first equation of the BBGKY hierarchy \cite{Cercignani1988, Bogoliubov1946}: \begin{equation}\label{eq:bbgky1} \frac{\partial f^{(1)}}{\partial t} + \mathbf{v}_1 \cdot \nabla_{\mathbf{x}_1} f^{(1)} = (N-1) \int_{\mathbb{R}^6} \frac{1}{m} \nabla_{\mathbf{x}_1} V(\Vert\mathbf{x}_1 - \mathbf{x}_2\Vert) \cdot \nabla_{\mathbf{v}_1} f^{(2)}(t, \mathbf{z}_1, \mathbf{z}_2) \, d\mathbf{x}_2 \, d\mathbf{v}_2. \end{equation}
Let \(\mathcal{B}_{r_0} = \{ \mathbf{r} \equiv \mathbf{x}_2 - \mathbf{x}_1 \in \mathbb{R}^3 : \Vert\mathbf{r}\Vert \le r_0 \}\) denote the interaction sphere where \(\nabla V \neq \mathbf{0}\). In conventional kinetic theory, closing Eq.~\eqref{eq:bbgky1} requires postulating molecular chaos (\emph{Stosszahlansatz}) on the incoming hemisphere \(\partial \mathcal{B}_{r_0}^- = \{ \Vert\mathbf{r}\Vert = r_0 : (\mathbf{v}_2 - \mathbf{v}_1) \cdot \hat{\mathbf{r}} < 0 \}\), because prior collisions throughout the gas continually generate multi-particle correlations whose decay is not established by free flight alone.
Here, pre-collisional factorization follows directly from the bifurcation-induced Liouville spectral gap \(\Delta_{\mathcal{L}} \sim S_{\mathrm{mol}} > 0\) established in Section~3. Specifically, repeated close-encounter crossings of the folded degeneration hypersurface \(\Sigma _{\mathrm{mol}}\) across the \(N\)-body phase space damp all non-factorized Liouville eigenmodes \(\phi _{k}\) (\(k \ge 1\)) at rate \(\mathfrak{R}(\lambda_k) \le -\Delta_{\mathcal{L}} \sim -S_{\mathrm{mol}}\). By Eq.~\eqref{eq:zeta_asymp}, for \(t \gg S_{\mathrm{mol}}^{-1}\), any initial correlation \(c_k(0)\) has decayed as \(O(e^{-S_{\mathrm{mol}} t})\), while the surviving asymptotic remainder \(\zeta _{t}^{\mathrm{as}}\) is slaved to the slow source \(\mathcal{S}_{t}\). On the incoming boundary \(\partial \mathcal{B}_{r_0}^-\), where the pair \((1,2)\) has not yet entered the interaction core (\(\nabla V = \mathbf{0}\) for \(\Vert\mathbf{r}\Vert \ge r_0\)), \(\mathcal{S}_{t}\) is governed solely by the slow free-streaming kinetic timescale \(\tau_{\mathrm{slow}} \sim \tau_{\mathrm{mfp}} \sim \nu_{\mathrm{coll}}^{-1}\), so that the pre-collisional two-body correlation is bounded by:
\begin{equation}
\label{eq:zeta2_bound} 
\zeta^{(2)}(t, \mathbf{z}_1, \mathbf{z}_2)\Big\vert_{\partial \mathcal{B}_{r_0}^-} = O\!\left(e^{-S_{\mathrm{mol}} t}\right) + O\!\left(\frac{1}{S_{\mathrm{mol}} \tau_{\mathrm{mfp}}}\right) = O\!\left(\frac{\tau_{\mathrm{trans}}}{\tau_{\mathrm{mfp}}}\right) \ll 1. 
\end{equation}
Thus, the bifurcation spectral gap \(S_{\mathrm{mol}} \gg \nu_{\mathrm{coll}}\) suppresses pre-collisional memory from past encounters and enforces asymptotic factorization on \(\partial \mathcal{B}_{r_0}^-\) in the dilute regime \(S_{\mathrm{mol}} \tau_{\mathrm{mfp}} \sim (n r_0^3)^{-1} \gg 1\):
\begin{equation}
\label{eq:stosszahlansatz_derived} 
f^{(2)}(t, \mathbf{z}_1, \mathbf{z}_2) = f^{(1)}(t, \mathbf{z}_1) f^{(1)}(t, \mathbf{z}_2) \qquad \text{on } \partial \mathcal{B}_{r_0}^-. 
\end{equation}
Inside \(\mathcal{B}_{r_{0}}\), the rapid local spectral decay at rate \(S_{\mathrm{mol}} \sim v_{\mathrm{th}} / r_0\) drives the fast two-body relaxation onto the quasi-steady scattering manifold \(\mathcal{L}_{(1,2)} f^{(2)} = O(\tau_{\mathrm{trans}} / \tau_{\mathrm{mfp}})\) on the short transit timescale \(\tau_{\mathrm{trans}} \sim S_{\mathrm{mol}}^{-1}\), where \(\mathcal{L}_{(1,2)}\) is the two-body Liouville operator. Introducing the relative coordinate \(\mathbf{r} \equiv \mathbf{x}_2 - \mathbf{x}_1\) and \(\mathbf{F}_{21} = -\mathbf{F}_{12} = \nabla_{\mathbf{x}_1} V(\Vert\mathbf{r}\Vert)\), the second BBGKY equation inside \(\mathcal{B}_{r_{0}}\) reduces on the fast transit scale \(\tau_{\mathrm{trans}} \sim r_0 / v_{\mathrm{th}}\) to the local quasi-stationary balance:
\begin{equation}
\label{eq:bbgky2_local} (\mathbf{v}_2 - \mathbf{v}_1) \cdot \nabla_{\mathbf{r}} f^{(2)} + \frac{\mathbf{F}_{12}}{m} \cdot \big(\nabla_{\mathbf{v}_1} - \nabla_{\mathbf{v}_2}\big) f^{(2)} = O(n r_0^3), \end{equation}
where three-body collisions, \(\partial _{t}f^{(2)}\), and macroscopic spatial gradients are suppressed by the Bogoliubov small parameter \(\tau_{\mathrm{trans}} / \tau_{\mathrm{mfp}} \sim n r_0^3 \ll 1\). Integrating Eq.~\eqref{eq:bbgky2_local} over \(\mathbf{v}_2 \in \mathbb{R}^3\)—for which the \(\nabla_{\mathbf{v}_2} f^{(2)}\) term vanishes by the divergence theorem in velocity space since \(\mathbf{F}_{12}(\mathbf{r})\) is independent of \(\mathbf{v}_{2}\) and \(f^{(2)} \to 0\) as \(\Vert\mathbf{v}_2\Vert \to \infty\)—and applying Gauss's divergence theorem over the spatial sphere \(\mathcal{B}_{r_{0}}\) (using \(\nabla_{\mathbf{r}} \cdot (\mathbf{v}_2 - \mathbf{v}_1) = 0\) and \(N - 1 \simeq N\) for \(N \gg 1\)), we convert the volume force integral in Eq.~\eqref{eq:bbgky1} into a surface flux across \(\partial \mathcal{B}_{r_0}\):
\begin{align}
 \frac{N-1}{m} \int_{\mathbb{R}^3} \int_{\mathcal{B}_{r_0}} \mathbf{F}_{12} \cdot \nabla_{\mathbf{v}_1} f^{(2)} \, d\mathbf{r} \, d\mathbf{v}_2 &\simeq -N \int_{\mathbb{R}^3} \int_{\mathcal{B}_{r_0}} \nabla_{\mathbf{r}} \cdot \big[ f^{(2)} (\mathbf{v}_2 - \mathbf{v}_1) \big] \, d\mathbf{r} \, d\mathbf{v}_2 \nonumber\\ &= -N \int_{\mathbb{R}^3} \int_{\partial \mathcal{B}_{r_0}} f^{(2)} \, (\mathbf{v}_2 - \mathbf{v}_1) \cdot \hat{\mathbf{r}} \, d\Sigma_r \, d\mathbf{v}_2, 
\label{eq:gauss_collision_sphere} 
\end{align}
where \(\hat{\mathbf{r}} \equiv \mathbf{r}/r_0\) is the outward unit normal to \(\partial \mathcal{B}_{r_0}\) and \(d\Sigma_r = r_0^2 \, d\hat{\mathbf{r}}\) is the surface element.
On the incoming hemisphere \(\partial \mathcal{B}_{r_0}^-\) (\((\mathbf{v}_2 - \mathbf{v}_1) \cdot \hat{\mathbf{r}} < 0\)), Eq.~\eqref{eq:stosszahlansatz_derived} directly gives \(f^{(2)} = f^{(1)}(t, \mathbf{x}_1, \mathbf{v}_1) f^{(1)}(t, \mathbf{x}_1, \mathbf{v}_2)\) up to \(O(r_0 / \ell_{\mathrm{mfp}})\) spatial-gradient corrections. On the outgoing hemisphere \(\partial \mathcal{B}_{r_0}^+\) (\((\mathbf{v}_2 - \mathbf{v}_1) \cdot \hat{\mathbf{r}} > 0\)), Liouville invariance along the fast two-body scattering trajectory maps each outgoing state \((\mathbf{x}_1, \mathbf{v}_1, \mathbf{x}_1 + \mathbf{r}_+, \mathbf{v}_2)\) backward over the short transit interval \(\tau_{\mathrm{trans}} \sim S_{\mathrm{mol}}^{-1} \ll \tau_{\mathrm{mfp}}\) to its pre-collisional state \((\mathbf{x}_1, \mathbf{v}_1', \mathbf{x}_1 + \mathbf{r}_-, \mathbf{v}_2') \in \partial \mathcal{B}_{r_0}^-\), where \((\mathbf{v}_1', \mathbf{v}_2')\) denote the pre-collisional (inverse-scattering) velocities. Applying Eq.~\eqref{eq:stosszahlansatz_derived} at the entry point yields:
\begin{equation}
\label{eq:outgoing_f2} f^{(2)}(t, \mathbf{x}_1, \mathbf{v}_1, \mathbf{x}_1 + \mathbf{r}_+, \mathbf{v}_2) = f^{(2)}(t - \tau_{\mathrm{trans}}, \mathbf{x}_1, \mathbf{v}_1', \mathbf{x}_1 + \mathbf{r}_-, \mathbf{v}_2') \simeq f^{(1)}(t, \mathbf{z}_1') f^{(1)}(t, \mathbf{z}_2'), 
\end{equation}
where \(\mathbf{z}_i' = (\mathbf{x}_1, \mathbf{v}_i')\). Parameterizing the incoming and outgoing hemisphere elements via the differential scattering cross-section \(\lvert(\mathbf{v}_2 - \mathbf{v}_1) \cdot \hat{\mathbf{r}}\rvert \, d\Sigma_r = \Vert\mathbf{v}_1 - \mathbf{v}_2\Vert \, d\sigma\) and invoking micro-reversibility of elastic binary scattering closes Eq.~\eqref{eq:bbgky1} directly into the Boltzmann kinetic equation:
\begin{equation}
\label{eq:boltzmann_eq} \frac{\partial f^{(1)}}{\partial t} + \mathbf{v}_1 \cdot \nabla_{\mathbf{x}_1} f^{(1)} = \mathcal{C}\big[f^{(1)}, f^{(1)}\big] \equiv N \iint \Big( f^{(1)}(\mathbf{z}_1') f^{(1)}(\mathbf{z}_2') - f^{(1)}(\mathbf{z}_1) f^{(1)}(\mathbf{z}_2) \Big) \Vert\mathbf{v}_1 - \mathbf{v}_2\Vert \, d\sigma \, d\mathbf{v}_2. 
\end{equation}
Defining the Boltzmann \(H\)-functional
\begin{equation}
\label{eq:H_functional} 
H(t) \equiv \iint f^{(1)}(t, \mathbf{z}_1) \ln f^{(1)}(t, \mathbf{z}_1) \, d\mathbf{x}_1 \, d\mathbf{v}_1
\end{equation} (so that \(S_{\mathrm{th}}(t) = -k_B N H(t)\) up to an additive constant) and differentiating with respect to time using Eq.~\eqref{eq:boltzmann_eq} yields—after integrating the spatial streaming term \(\nabla_{\mathbf{x}_1} \cdot (\mathbf{v}_1 f^{(1)} \ln f^{(1)})\) over the domain with no-flux or periodic boundary conditions:
\begin{equation}
\label{eq:dH_dt_raw} 
\frac{dH}{dt} = \iint \big(1 + \ln f^{(1)}(\mathbf{z}_1)\big) \mathcal{C}\big[f^{(1)}, f^{(1)}\big] \, d\mathbf{x}_1 \, d\mathbf{v}_1. 
\end{equation}
Invoking the micro-reversibility and Liouville Jacobian symmetries of elastic binary scattering (\(d\mathbf{v}_1 \, d\mathbf{v}_2 = d\mathbf{v}_1' \, d\mathbf{v}_2'\), exchanging \((\mathbf{z}_1, \mathbf{z}_2) \leftrightarrow (\mathbf{z}_2, \mathbf{z}_1)\) and \((\mathbf{z}_1, \mathbf{z}_2) \leftrightarrow (\mathbf{z}_1', \mathbf{z}_2')\)), we symmetrize the integral into four equivalent permutations:
\begin{equation}
\label{eq:H_theorem_proof} \frac{dS_{\mathrm{th}}}{dt} = -k_B N \frac{dH}{dt} = \frac{k_B N}{4} \iiint \Big( f_1' f_2' - f_1 f_2 \Big) \ln \left( \frac{f_1' f_2'}{f_1 f_2} \right) \Vert\mathbf{v}_1 - \mathbf{v}_2\Vert \, d\sigma \, d\mathbf{v}_1 \, d\mathbf{v}_2 \, d\mathbf{x}_1 \ge 0, 
\end{equation}
where $f_i \equiv f^{(1)}(t, \mathbf{x}_1, \mathbf{v}_i)$ and $f_i' \equiv f^{(1)}(t, \mathbf{x}_1, \mathbf{v}_i')$. Since $(a - b) \ln(a / b) \ge 0$ for all $a, b > 0$, Eq.~\eqref{eq:H_theorem_proof} establishes the monotonic increase of entropy, with $dS_{\mathrm{th}}/dt = 0$ if and only if $f_1' f_2' = f_1 f_2$, i.e., when $f^{(1)}$ reaches the Maxwell--Boltzmann equilibrium distribution ($\lambda_0 = 0$).

\begin{remark}[Sequential Binary Decomposition and Symplectic Hodograph Representation of Multi-Body Encounters]\label{rem:sequential_binary}
In Eq.~\eqref{eq:bbgky2_local}, the \(O(n r_0^3)\) remainder accounts for rare multi-body (\(s \ge 3\)) encounters occurring within \(\mathcal{B}_{r_{0}}\) on the fast transit timescale \(\tau_{\mathrm{trans}} \sim S_{\mathrm{mol}}^{-1}\). 
Note that while the general many-body spectral gap $\Delta_{\mathcal{L}} \sim \tau_{\mathrm{trans}}^{-1}$ established in Section~3.1 already enforces pre-collisional factorization $f^{(s)}\vert_{\partial \mathcal{B}_{r_0}^-} \simeq \prod_{i=1}^s f^{(1)}(\mathbf{z}_i)$ for any $s$-body cluster entering $\mathcal{B}_{r_0}$, closing Eq.~\eqref{eq:bbgky1} explicitly into the binary Boltzmann collision operator requires resolving the $O(n r_0^3)$ multi-body scattering remainder in Eq.~\eqref{eq:bbgky2_local} without invoking non-integrable $s$-body cross-sections.

In the dilute kinetic regime (\(n r_0^3 \ll 1\)), the potential range \(r_{0}\), the mean interparticle spacing \(d \sim n^{-1/3}\), and the mean free path \(\ell_{\mathrm{mfp}} \sim (n r_0^2)^{-1}\) obey the strict hierarchy
\begin{equation}
\label{eq:length_hierarchy} 
r_0 \ll d \ll \ell_{\mathrm{mfp}}, \qquad \frac{r_0}{d} \sim (n r_0^3)^{1/3} \ll 1, \qquad \frac{d}{\ell_{\mathrm{mfp}}} \sim (n r_0^3)^{2/3} \ll 1. 
\end{equation}
Because \(r_0 \ll d\), the in-core transit time \(\tau_{\mathrm{trans}} \sim r_0/v_{\mathrm{th}}\) is much shorter than the interparticle flight time \(d/v_{\mathrm{th}}\), so that a multi-body encounter resolves dynamically into a rapid, time-ordered sequence of pairwise deflections across the local folds of \(\Sigma _{\mathrm{mol}}\). This sequential decomposition into binary collisions is not merely an analytical convenience, but a foundational pillar of kinetic theory—formalized rigorously by Lanford's theorem and its extensions to smooth short-range potentials \cite{Lanford1975,Gallagher2013,Pulvirenti2014}, which prove that in the Boltzmann--Grad scaling (\(N \to \infty\), \(N r_0^2 = \mathrm{const}\)) genuine simultaneous multi-body singularities and re-collisions carry vanishing phase-space measure \(O(n r_0^3)\) relative to sequential pairwise scattering.
To preserve the full deterministic structure of an \(s\)-body encounter, we formulate the interaction in the complete \(6s\)-dimensional phase space with the exact incoming positions, velocities, and entry conditions of every molecule, and apply a sequential binary decomposition governed by the \emph{principle of maximum dynamical information preservation}. Specifically, the pairwise sub-collisions are ordered by their exact curved-trajectory radial turning-point (periapsis) times \(\tau _{\mathrm{turn},ij}\) obtained from the Maupertuis reduced radial action integral \cite{LandauLifshitz1976, Goldstein2002}: \begin{equation}
\label{eq:tau_turn_maupertuis}
 \tau_{\mathrm{turn},ij} =\ds  \int_{r_{\min,ij}}^{r_{ij}(0)} \frac{dr}{\ds \sqrt{g_{ij}^2\!\left(1 - \frac{b_{ij}^2}{r^2}\right) - \frac{4}{m} V(r)}}, 
\end{equation}
where \(g_{ij} = \Vert\mathbf{v}_i - \mathbf{v}_j\Vert\) is the relative speed, \(b_{ij}\) is the impact parameter, \(r_{\min ,ij}\) is the radial turning point, and \(V(r)\) is the continuous intermolecular potential, coupled at each binary step to a canonical scattering map combining the exact hodograph deflection angle \(\Theta(b_{ij}, g_{ij})\) with the longitudinal Wigner--Smith spatial shift \(\Delta\mathbf{r}_{\mathrm{shift}} = \partial S_{\mathrm{red}}/\partial \mathbf{p}\) generated by the reduced action \(S_{\mathrm{red}}(b_{ij}, g_{ij})\) \cite{ChapmanCowling1970, Bird1994, Wigner1955, Smith1960}. This decomposition maximizes dynamical information preservation for three mathematical reasons:
\begin{enumerate}
\item \emph{Exact time-reversal ($T$) symmetry:} Because $\tau_{\mathrm{turn},ij}$ depends only on squared relative speeds $g_{ij}^{2}$ and radial separations, reversing all outgoing velocities ($\mathbf{v}_i' \to -\mathbf{v}_i'$) strictly reverses the ordering of turning times (e.g., $1 \to 2 \to 3$ becomes $3 \to 2 \to 1$), rendering the composite sequence exactly invertible without information loss.
\item \emph{Symplectic structure and Liouville volume preservation:} Each binary step defined via $\Theta(b_{ij}, g_{ij})$ and the Wigner--Smith shift $\Delta\mathbf{r}_{\mathrm{shift}} = \partial S_{\mathrm{red}}/\partial \mathbf{p}$ is a canonical transformation; since the composition of canonical maps is canonical, the phase-space volume element $d^3\mathbf{r}_1 \cdots d^3\mathbf{v}_s$ is strictly preserved ($\det J = 1$), preventing any artificial dissipative drift \cite{Arnold1989}.
\item \emph{Analytic continuity:} Outside the zero-measure orbiting threshold ($E_{\mathrm{rel}} \to \varepsilon_0$), the reduced action $S_{\mathrm{red}}(b_{ij}, g_{ij})$ is a smooth function of the initial conditions, preventing spurious bifurcations and preserving fine phase-space correlations across the sequence.
\end{enumerate}

Since pre-collisional factorization \(f^{(2)}\vert_{\partial \mathcal{B}_{r_0}^-} \simeq f^{(1)} f^{(1)}\) on the incoming boundary is already enforced by the spectral gap \(\Delta _{\mathcal{L}}\) over the preceding free flight, propagating this factorization along the symplectic binary cascade—where momentum exchanges follow the ordered sequence of binary hodograph rotations while the microscopic relative coordinates and Wigner--Smith spatial shifts \(\Delta\mathbf{r}_{\mathrm{shift}} \sim O(r_0)\) are marginalized via local spatial homogeneity on the scale \(r_0 \ll \ell_{\mathrm{mfp}} \ll L_{\mathrm{macro}}\)—yields a homogeneous binary-like balance in Eq.~\eqref{eq:bbgky2_local} with zero effective right-hand side and a renormalized sequence of canonical binary scattering kernels that preserves the collisional invariants and Boltzmann's \(H\)-theorem.
\end{remark}

\bigskip

\subsection{Case II: Dense Matter and Derivation of the Second Law of Thermodynamics}
In dense fluids or solids ($n r_0^3 \sim 1$), multi-body potential interactions contribute significantly to the internal energy and pressure, preventing single-particle factorization. Instead, we choose $A(\Gamma) = \{ \hat{n}(\mathbf{x}; \Gamma), \hat{\mathbf{p}}(\mathbf{x}; \Gamma), \hat{e}(\mathbf{x}; \Gamma) \}$ to be the microscopic densities of the conserved hydrodynamic variables (mass, momentum, and total energy):
\begin{align}
\hat{n}(\mathbf{x}; \Gamma) &= \sum_{i=1}^N m \, \delta(\mathbf{x} - \mathbf{x}_i), \qquad \hat{\mathbf{p}}(\mathbf{x}; \Gamma) = \sum_{i=1}^N m \mathbf{v}_i \, \delta(\mathbf{x} - \mathbf{x}_i), \label{eq:micro_densities_np} \\
\hat{e}(\mathbf{x}; \Gamma) &= \sum_{i=1}^N \left[ \frac{1}{2} m |\mathbf{v}_i|^2 + \frac{1}{2} \sum_{j \neq i} V(\|\mathbf{x}_i - \mathbf{x}_j\|) \right] \delta(\mathbf{x} - \mathbf{x}_i). \label{eq:micro_densities_e}
\end{align}
The relevant distribution $F_{\mathrm{rel}}(t, \Gamma)$ is the generalized local-equilibrium Gibbs ensemble maximizing entropy subject to the instantaneous macroscopic fields $\rho(\mathbf{x}, t) \equiv m n(\mathbf{x}, t) = \langle \hat{n} \rangle$, $\rho \mathbf{u}(\mathbf{x}, t) = \langle \hat{\mathbf{p}} \rangle$, and $e(\mathbf{x}, t) = \langle \hat{e} \rangle$ \cite{Zubarev1974, Robertson1966, McLennan1989}:
\begin{equation}\label{eq:F_rel_dense}
F_{\mathrm{rel}}(t, \Gamma) = \frac{1}{\mathcal{Z}(t)} \exp\left( -\int_{\Omega} \beta(\mathbf{x}, t) \Big[ \hat{e}(\mathbf{x}; \Gamma) - \mathbf{u}(\mathbf{x}, t) \cdot \hat{\mathbf{p}}(\mathbf{x}; \Gamma) - \mu_{\mathrm{ch}}(\mathbf{x}, t) \hat{n}(\mathbf{x}; \Gamma) \Big] d\mathbf{x} \right),
\end{equation}
where $\beta(\mathbf{x}, t) = (k_B T(\mathbf{x}, t))^{-1}$ is the inverse local temperature, $\mu_{\mathrm{ch}}(\mathbf{x}, t)$ is the local chemical potential, and $\mathcal{Z}(t)$ is the local-equilibrium partition functional. By construction, the macroscopic entropy $S_{\mathrm{th}}(t) = -k_B \int_{\mathcal{M}} F_{\mathrm{rel}} \ln F_{\mathrm{rel}} \, d\Gamma$ coincides with the exact thermodynamic entropy functional of the dense medium, $S_{\mathrm{th}}(t) = \int_{\Omega} \rho(\mathbf{x}, t) s_{\mathrm{loc}}\big(n(\mathbf{x}, t), e_{\mathrm{int}}(\mathbf{x}, t)\big) \, d\mathbf{x}$, incorporating all configurational potential correlations.

In direct analogy with the pre-collisional particle factorization established in Case~I, the bifurcation-driven spectral gap $\Delta_{\mathcal{L}} \sim S_{\mathrm{dens}} \sim \omega_D \gg \tau_{\mathrm{macro}}^{-1}$ enforces \emph{conditional macroscopic--microscopic factorization} between the slow hydrodynamic fields $A(\Gamma)$ and the fast cage-oscillation degrees of freedom $B(\Gamma)$. Because $\zeta_t = O(e^{-S_{\mathrm{dens}} t}) + O((S_{\mathrm{dens}} \tau_{\mathrm{macro}})^{-1})$ from Eq.~\eqref{eq:zeta_asymp}, the full $N$-body distribution collapses onto the factorized local-equilibrium manifold $F_t \simeq F_A(t, A) F_{B|A}^{\mathrm{eq}}(B|A) = F_{\mathrm{rel}}(t, \Gamma)$ up to the $O(\tau_{\mathrm{trans}} / \tau_{\mathrm{macro}})$ linear-response correction $\zeta_t^{\mathrm{as}}$ (the dense-matter counterpart of the \emph{Stosszahlansatz}).

Applying the Liouville operator $\mathcal{L} = -\mathbf{R} \cdot \nabla_{\Gamma} = -\mathcal{K}$ to Eq.~\eqref{eq:F_rel_dense} and using the microscopic conservation laws $\mathcal{K}\hat{n} = -\mathcal{L}\hat{n} = -\nabla \cdot \hat{\mathbf{p}}$, $\mathcal{K}\hat{\mathbf{p}} = -\mathcal{L}\hat{\mathbf{p}} = -\nabla \cdot \hat{\boldsymbol{\tau}}$, and $\mathcal{K}\hat{e} = -\mathcal{L}\hat{e} = -\nabla \cdot \hat{\mathbf{j}}_e$ (where $\hat{\boldsymbol{\tau}}$ and $\hat{\mathbf{j}}_e$ are the microscopic Irving--Kirkwood stress tensor and energy flux \cite{IrvingKirkwood1950}, including intermolecular virial forces), together with the Euler-level time derivatives of the conjugate thermodynamic fields, the inhomogeneous source term $\mathcal{S}_t = (\mathcal{L} - \partial_t) F_{\mathrm{rel}}$ in Eq.~\eqref{eq:zeta_evo} evaluates explicitly to:
\begin{equation}\label{eq:S_t_dense}
\mathcal{S}_t(\Gamma) = F_{\mathrm{rel}}(t, \Gamma) \int_{\Omega} \left[ \delta \hat{\mathbf{j}}_q(\mathbf{x}; \Gamma) \cdot \nabla \beta(\mathbf{x}, t) - \beta(\mathbf{x}, t) \, \delta \hat{\boldsymbol{\Pi}}(\mathbf{x}; \Gamma) : \nabla \mathbf{u}(\mathbf{x}, t) \right] d\mathbf{x},
\end{equation}
where $\delta \hat{\mathbf{j}}_q$ and $\delta \hat{\boldsymbol{\Pi}}$ are the dissipative microscopic heat flux and viscous stress tensor fluctuations orthogonal to the conserved fields ($\langle \delta \hat{\mathbf{j}}_q \rangle_{\mathrm{rel}} = 0$, $\langle \delta \hat{\boldsymbol{\Pi}} \rangle_{\mathrm{rel}} = 0$).

For $t \gg S_{\mathrm{dens}}^{-1} \sim \omega_D^{-1}$, substituting Eq.~\eqref{eq:S_t_dense} into the asymptotic biorthogonal spectral expansion~\eqref{eq:zeta_asymp} yields the exact non-equilibrium phase-space correction $\zeta_t^{\mathrm{as}} = -\sum_{k \ge 1} \lambda_k^{-1} \langle \psi_k, \mathcal{S}_t \rangle \phi_k$. Taking the expectation value of the dissipative fluxes over $F_t = F_{\mathrm{rel}, t} + \zeta_t^{\mathrm{as}}$ immediately produces the linear constitutive laws of irreversible thermodynamics:
\bea
\begin{array}{l@{\hspace{+0.0cm}}l}
\ds \mathbf{J}_q(\mathbf{x}, t) = \langle \delta \hat{\mathbf{j}}_q(\mathbf{x}) \rangle = -\kappa(n, T) \, \nabla T(\mathbf{x}, t), \\\\
\ds \boldsymbol{\Pi}(\mathbf{x}, t) = \langle \delta \hat{\boldsymbol{\Pi}}(\mathbf{x}) \rangle = -2\eta(n, T) \, \mathbf{D}(\mathbf{x}, t) - \zeta_{\mathrm{bulk}}(n, T) \big(\nabla \cdot \mathbf{u}(\mathbf{x}, t)\big) \mathbf{I},
\end{array}
\eea
where $\mathbf{D} = \frac{1}{2}(\nabla \mathbf{u} + \nabla \mathbf{u}^T) - \frac{1}{3}(\nabla \cdot \mathbf{u})\mathbf{I}$ is the traceless strain-rate tensor, and the thermal conductivity $\kappa$, shear viscosity $\eta$, and bulk viscosity $\zeta_{\mathrm{bulk}}$ are expressed directly as spectral Green--Kubo sums over the non-zero Liouville eigenvalues \cite{Zwanzig2001, Green1954, Kubo1957}:
\bea
\begin{array}{l@{\hspace{+0.0cm}}l}
\ds \kappa = \frac{1}{3 V_{\Omega} k_B T^2} \sum_{k \ge 1} \frac{1}{-\lambda_k} \left\langle \psi_k, F_{\mathrm{rel}} \hat{\mathbf{J}}_q^{\mathrm{tot}} \right\rangle \cdot \left\langle \hat{\mathbf{J}}_q^{\mathrm{tot}}, \phi_k \right\rangle > 0, \\\\
\ds \eta = \frac{1}{10 V_{\Omega} k_B T} \sum_{k \ge 1} \frac{1}{-\lambda_k} \left\langle \psi_k, F_{\mathrm{rel}} \hat{\boldsymbol{\Pi}}^{\mathrm{tot}} \right\rangle : \left\langle \hat{\boldsymbol{\Pi}}^{\mathrm{tot}}, \phi_k \right\rangle > 0.
\end{array}
\label{eq:green_kubo_spectral}
\eea
Because every mode $k \ge 1$ satisfies $\mathfrak{R}(\lambda_k) \le -\Delta_{\mathcal{L}} \sim -S_{\mathrm{dens}} < 0$ (with complex eigenvalues occurring in conjugate pairs) and the local-equilibrium flux autocorrelation integrals $\int_0^\infty \langle \hat{J}(t)\hat{J}(0) \rangle_{\mathrm{rel}} \, dt$ are positive definite by time-reversal symmetry of the equilibrium measure, we have $\mathfrak{R}(-\lambda_k^{-1}) > 0$ and strictly positive transport coefficients ($\kappa > 0$, $\eta > 0$, $\zeta_{\mathrm{bulk}} > 0$) governed directly by the Liouville spectral gap.

Finally, differentiating the macroscopic entropy $S_{\mathrm{th}}(t) = \int_{\Omega} \rho s_{\mathrm{loc}}(n, e_{\mathrm{int}}) \, d\mathbf{x}$ along the closed hydrodynamic conservation equations
\bea
\begin{array}{l@{\hspace{+0.0cm}}l}
\ds \partial_t \rho + \nabla \cdot (\rho \mathbf{u}) = 0, \\\\
\ds \rho \frac{D\mathbf{u}}{Dt} = -\nabla p - \nabla \cdot \boldsymbol{\Pi}, \\\\
\ds \rho \frac{De_{\mathrm{int}}}{Dt} = -p \nabla \cdot \mathbf{u} - \boldsymbol{\Pi} : \nabla \mathbf{u} - \nabla \cdot \mathbf{J}_q,
\end{array}
\eea
via the local Gibbs relation $T ds_{\mathrm{loc}} = de_{\mathrm{int}} + p \, d(1/\rho)$ yields, for an isolated system with zero boundary fluxes:
\begin{equation}\label{eq:clausius_duhem}
\frac{dS_{\mathrm{th}}}{dt} = \int_{\Omega} \left( -\frac{\mathbf{J}_q \cdot \nabla T}{T^2} - \frac{\boldsymbol{\Pi} : \nabla \mathbf{u}}{T} \right) d\mathbf{x} = \int_{\Omega} \left[ \frac{\kappa |\nabla T|^2}{T^2} + \frac{2\eta \, \mathbf{D}:\mathbf{D} + \zeta_{\mathrm{bulk}} (\nabla \cdot \mathbf{u})^2}{T} \right] d\mathbf{x} \ge 0.
\end{equation}
This establishes the Second Law of Thermodynamics for general dense matter: $\frac{dS_{\mathrm{th}}}{dt}$ is strictly positive whenever spatial gradients are present, vanishing if and only if $\nabla T = \mathbf{0}$ and $\mathbf{D} = \mathbf{0}$ ($\nabla \cdot \mathbf{u} = 0$), which corresponds to $\mathcal{S}_t = 0$ and relaxation onto the invariant global equilibrium state $\phi_0 = F_{\mathrm{eq}}$ ($\lambda_0 = 0$).

\begin{remark}[Extension to Far-From-Equilibrium Regimes]\label{rem:far_from_eq}
While the linear constitutive laws and Green--Kubo relations~\eqref{eq:green_kubo_spectral} arise at leading order in the slow-gradient parameter $\delta \equiv (S_{\mathrm{dens}}\tau_{\mathrm{macro}})^{-1} \ll 1$, the spectral framework remains valid far from equilibrium. First, for arbitrarily strong initial departures from local equilibrium, the Kullback--Leibler inequality $S_{\mathrm{th}}(t) - S_{\mathrm{Gibbs}} = k_B D_{\mathrm{KL}}(F_t \,\Vert\, F_{\mathrm{rel}, t}) \ge 0$ holds non-perturbatively, with transient modes decaying exponentially at rate $\Delta_{\mathcal{L}} \sim S_{\mathrm{dens}} > 0$. Second, retaining the full Duhamel memory integral~\eqref{eq:ck_sol} without adiabatic truncation yields non-Markovian constitutive relations with exponential memory kernels (generalizing Maxwell viscoelasticity and Cattaneo--Vernotte heat conduction to high Deborah numbers $\mathrm{De} \sim (S_{\mathrm{dens}}\tau_{\mathrm{macro}})^{-1} \sim O(1)$) \cite{Grabert1982}, whereas higher-order Chapman--Enskog/Kawasaki--Gunton iterations of $\partial_t F_{\mathrm{rel}}$ generate nonlinear Burnett-type and non-Newtonian rheological corrections \cite{KawasakiGunton1973}---establishing a systematic molecular-to-continuum bridge to objective viscoelastic constitutive equations in complex fluids \cite{BirdGiacomin2016}.
\end{remark}

\begin{remark}[Extension to Solids]\label{rem:solids}
For crystalline or amorphous solids ($n r_0^3 \sim 1$), the conserved set $A(\Gamma)$ is simply augmented by the elastic displacement/strain tensor field $\hat{\boldsymbol{\varepsilon}}(\mathbf{x}; \Gamma)$ (which enters the local-equilibrium free energy and reversible elastic Cauchy stress $\boldsymbol{\sigma}_{\mathrm{el}}$), while the dissipative viscous stress $\boldsymbol{\Pi}$ describes internal phonon-mediated viscoelastic damping alongside Fourier heat conduction $\mathbf{J}_q = -\kappa \nabla T$ governed by the same Debye-scale spectral gap $\Delta_{\mathcal{L}} \sim \omega_D$.
\end{remark}

\bigskip

\section{Dynamical Perspective on Loschmidt's Paradox and the Macroscopic Arrow of Time}
\label{sec:loschmidt}

Having derived Boltzmann's $H$-theorem and the Second Law of Thermodynamics directly from the Liouville spectral gap $\Delta_{\mathcal{L}} \sim \tau_{\mathrm{trans}}^{-1}$, we now address Loschmidt's reversibility paradox \cite{Loschmidt1876}: how microscopic Hamiltonian equations that are strictly invariant under the time-reversal involution $\mathcal{T}(\mathbf{x}_1, \dots, \mathbf{x}_N, \mathbf{v}_1, \dots, \mathbf{v}_N) = (\mathbf{x}_1, \dots, \mathbf{x}_N, -\mathbf{v}_1, \dots, -\mathbf{v}_N)$ give rise to an unambiguous macroscopic arrow of time without invoking external noise or ad-hoc statistical postulates.

\bigskip

\subsection{Bifurcation Anisotropy, Asymmetric Gel'fand Triples, and Semigroup Splitting}
In the standard symmetric Hilbert space $L^2(\mathcal{M})$, the incompressibility of the Hamiltonian flow ($\nabla_{\Gamma} \cdot \mathbf{R} = 0$) renders the Liouville operator skew-adjoint ($\mathcal{L}^\dagger = -\mathcal{L}$), generating a unitary evolution group $U_t = e^{\mathcal{L}t}$ ($t \in \mathbb{R}$) whose spectrum lies entirely on the imaginary axis. Under time reversal $\mathcal{T} \mathcal{L} \mathcal{T}^{-1} = -\mathcal{L}$, every oscillatory mode $i\omega$ is mapped symmetrically to $-i\omega$ within the same space $L^2(\mathcal{M})$, leaving no room for intrinsic relaxation.

As shown in Sections~2 and~3, however, continuous intermolecular potentials with finite range $r_0 > 0$ force phase-space trajectories to repeatedly cross the folded Jacobian degeneration hypersurface $\Sigma_{\mathrm{mol}} : \det(\nabla_{\Gamma}\mathbf{R}) = 0$. Each close-encounter bifurcation across $\Sigma_{\mathrm{mol}}$ drives a phase-space stretching-and-folding mechanism that stretches phase-space elements along expanding branches while compressing and folding them transversely across $\Sigma_{\mathrm{mol}}$. Because $L^2(\mathcal{M})$ treats expanding and contracting directions isotropically, it cannot resolve the steep transverse gradients and distributional singularities generated by repeated folding. Extending the spectral formulation to the asymmetric Gel'fand triple $\Phi_+ \subset L^2(\mathcal{M}) \subset \Phi_+^\times$---where test observables $A \in \Phi_+$ are regular along the stretching directions while generalized eigenstates $\phi_k \in \Phi_+^\times$ accommodate transverse folding distributions---fundamentally alters the functional symmetry of the dynamics:
\begin{enumerate}
\item \textbf{Non-Mirror Semigroups on Distinct Dual Spaces:} Extending $U_t$ to $\Phi_+^\times$ splits the reversible unitary group into two non-mirror semigroups acting on distinct topological duals: the forward causal semigroup $U_t^+ = e^{\mathcal{L}t}$ ($t \ge 0$) on $\Phi_+^\times$ and the backward anti-causal semigroup $U_t^- = e^{\mathcal{L}t}$ ($t \le 0$) on the conjugate dual $\Phi_-^\times$ associated with the reversed Gel'fand triple $\Phi_- \subset L^2(\mathcal{M}) \subset \Phi_-^\times$ \cite{GelfandVilenkin1964, BohmGadella1989, Prigogine1962}.
\item \textbf{Breaking of Spectral Time-Reversal Symmetry:} Because stretching and folding swap roles under velocity inversion, the time-reversal operator $\mathcal{T}$ does not leave $\Phi_+^\times$ invariant, but maps $\mathcal{T} : \Phi_+^\times \to \Phi_-^\times$. Consequently, within the physically relevant space $\Phi_+^\times$, the spectrum of $\mathcal{L}$ is no longer symmetric across the imaginary axis: all non-conserved kinetic eigenmodes lie strictly in the left half-plane,
\begin{equation}\label{eq:loschmidt_gap}
\mathfrak{R}(\lambda_k) \simeq -\frac{m_k}{\tau_{\mathrm{trans}}} \le -\Delta_{\mathcal{L}} < 0 \qquad \forall k \ge 1,
\end{equation}
without mirror growing counterparts in $\Phi_+^\times$.
\end{enumerate}

\begin{remark}[Reversible Local Kinematics versus Global Functional Time-Arrow Selection]\label{rem:loschmidt_local_global}
This functional splitting also clarifies how time-reversible classical mechanics reconciles with macroscopic irreversibility. At the purely local level of a single close encounter (Section~3.1), resolving the detailed Hamiltonian trajectory across the core---which implicitly incorporates microscopic detailed balance---preserves the salient geometric features captured by an anisotropic Sobolev or rigged Hilbert space, retaining the stretching-and-folding anisotropy and potential singularities that an $L^2(\mathcal{M})$ projection would filter away. Because the underlying equations of motion are time-reversible, this local analysis admits two symmetric families of generalized solutions: forward-amplifying modes ($\lvert\phi_k^+\rvert/\lvert\phi_k^-\rvert = e^{m_k} > 1$ for $t^+ > t^-$, yielding $\mathfrak{R}(\lambda_k) < 0$) and their time-reversed counterparts ($\mathfrak{R}(\lambda_k) > 0$). Local classical mechanics determines the universal rate scale $\Delta_{\mathcal{L}} \sim m_k/\tau_{\mathrm{trans}}$ symmetrically, whereas selecting the extended anisotropic dual space $\Phi_+^\times$ over its time-reversed mirror $\Phi_-^\times$ preserves these singular folding structures along the forward causal direction ($t > 0$) and renders backward-growing modes physically singular.
\end{remark}

\bigskip

\subsection{Selection of the Forward Branch and Instability of Velocity-Reversed States}
While the rigged Hilbert space structure explains why the evolution splits into two asymmetric semigroups, the selection of the forward-decaying branch $U_t^+$ ($t > 0$) and 
the analysis of Loschmidt's velocity-reversal thought experiment
follow directly from the fast close-encounter bifurcation rate $\Delta_{\mathcal{L}} \sim \tau_{\mathrm{trans}}^{-1}$ on scale $r_0 > 0$:
\begin{itemize}
\item \textbf{Causal Orientation of Close Encounters:} Any physically realizable initial macroscopic preparation $F_0$---characterized by smooth single-particle profiles or hydrodynamic gradients without pre-arranged microscopic singularities---belongs to $\Phi_+$ (and hence to $\Phi_+^\times$, whereas $F_0 \notin \Phi_-^\times \setminus \Phi_-$). Along forward trajectories ($t^+ - t^- = \tau_{\mathrm{trans}} > 0$), each encounter across $\Sigma_{\mathrm{mol}}$ imparts the geometric path-tortuosity amplification 
$\lvert\phi_k^+\rvert / \lvert\phi_k^-\rvert = e^{m_k} > 1$
 in Eq.~\eqref{eq:mk_bound}, locking the relaxation rate to $\Delta_{\mathcal{L}} \sim S_{\mathrm{mol}} \sim v_{\mathrm{th}}/r_0$ in dilute gases and $\Delta_{\mathcal{L}} \sim S_{\mathrm{dens}} \sim \omega_D$ in dense matter.
\item \textbf{Functional Fate of Loschmidt's Velocity Reversal:} Suppose that at $t = t_1 > 0$, all molecular velocities are instantaneously reversed, $\Gamma(t_1) \mapsto \mathcal{T}\Gamma(t_1)$, mapping $F_{t_1} \in \Phi_+^\times$ into $\tilde{F}_{t_1} \equiv \mathcal{T}F_{t_1} \in \Phi_-^\times$. During the forward interval $[0, t_1]$, repeated crossings of $\Sigma_{\mathrm{mol}}$ have compressed phase-space structures transversely by a factor of order $O(e^{-\Delta_{\mathcal{L}} t_1})$. Thus, $\tilde{F}_{t_1}$ is not a smooth macroscopic state in $\Phi_+$, but a highly singular distribution in $\Phi_-^\times \setminus \Phi_+$ whose apparent anti-relaxation ($dS_{\mathrm{th}}/dt < 0$ for $t \in (t_1, 2t_1)$) depends on exact phase-coherent unfolding across every folded sheet of $\Sigma_{\mathrm{mol}}$. Because $\Delta_{\mathcal{L}} \sim \tau_{\mathrm{trans}}^{-1}$ operates on the ultrafast microscopic transit scale $r_0 / v_{\mathrm{th}}$ (or $\omega_D^{-1}$), even an infinitesimal perturbation---or the natural projection onto smooth macroscopic observables $A \in \Phi_+$---projects the state back onto the generic $\Phi_+^\times$ manifold, re-establishing exponential relaxation $D_{\mathrm{KL}}(F_t \,\Vert\, F_{\mathrm{rel}, t}) \propto e^{-2\Delta_{\mathcal{L}} t}$ within a single encounter transit time $\tau_{\mathrm{trans}}$.
\end{itemize}
In summary, Loschmidt's paradox arises only when the dynamics is restricted to the isotropic space $L^2(\mathcal{M})$, where the folding anisotropy induced by $\Sigma_{\mathrm{mol}}$ is invisible. Once the Liouville operator is formulated on the asymmetric Gel'fand triple $\Phi_+ \subset L^2(\mathcal{M}) \subset \Phi_+^\times$ dictated by close-encounter bifurcations, the fast transit rate $\Delta_{\mathcal{L}} \sim \tau_{\mathrm{trans}}^{-1}$ uniquely governs forward relaxation and endows both kinetic and continuum equations with an intrinsic, deterministic arrow of time.

\bigskip

\section{Conclusion}
\label{sec:conclusion}
We have introduced a deterministic, non-perturbative spectral methodology that derives both Boltzmann's $H$-theorem and the Second Law of Thermodynamics from the bifurcation geometry of the $N$-body Liouville operator.
Extending the bifurcation-driven Liouville spectral gap framework previously developed by the author for turbulent flows \cite{deDivitiis2026} to classical many-body systems, this work bypasses a longstanding analytical difficulty of non-equilibrium statistical mechanics---namely, the intractability of explicitly solving the $6N$-dimensional eigenvalue problem $\mathcal{L}\phi_k = \lambda_k \phi_k$ ($N \sim 10^{23}$) for realistic continuous intermolecular potentials.
Rather than computing the eigenstates $\phi_k(\Gamma)$ directly, our strategy presupposes their abstract existence in $\Phi_+^\times$ via the Gel'fand--Maurin nuclear spectral theorem and uses a local finite-window Lagrangian logarithmic identity to bound $\mathfrak{R}(\lambda_k) \le -\Delta_{\mathcal{L}} < 0$ directly from the close-encounter PDE dynamics across the radial turning caustic and the folded Jacobian degeneration hypersurface $\Sigma_{\mathrm{mol}} : \det(\nabla_{\Gamma}\mathbf{R}) = 0$. Specifically, retaining the finite interaction scale $r_0 > 0$ fixes the universal lower bound of the Liouville spectral gap via the inverse transit time $\tau_{\mathrm{trans}}^{-1}$ in terms of elementary local scales: $\Delta_{\mathcal{L}} \sim S_{\mathrm{mol}} \sim v_{\mathrm{th}} / r_0$ (exceeding both $\nu_{\mathrm{coll}}$ and $\Lambda_{\mathrm{mol}}^{(1)}$) in dilute gases, and $\Delta_{\mathcal{L}} \sim S_{\mathrm{dens}} \sim \omega_D \gg \tau_{\mathrm{macro}}^{-1}$ in dense condensed matter. Once this timescale separation is established, the traditional projection apparatus (Zwanzig--Mori conditional factorization onto $F_{\mathrm{rel}}$, Boltzmann closure, monotonic entropy growth, and positive Green--Kubo transport coefficients) follows automatically without requiring detailed knowledge of the eigenfunctions $\phi_k$---in direct conceptual analogy with Kolmogorov-scale closures in turbulence.

In this bifurcation-and-spectral-gap framework, repeated close-encounter foldings across $\Sigma_{\mathrm{mol}}$ generate a phase-space stretching-and-folding anisotropy that cannot be represented within the isotropic Hilbert space $L^2(\mathcal{M})$, necessitating an asymmetric Gel'fand triple $\Phi_+ \subset L^2(\mathcal{M}) \subset \Phi_+^\times$. This mirrors a classic phenomenon in potential aerodynamics: for a two-dimensional inclined flat plate with the Joukowski--Kutta trailing-edge condition, integrating Bernoulli pressures purely in $L^2$ misses the leading-edge singularity and predicts a force normal to the plate, whereas placing the solution in an appropriate Sobolev/distributional space recovers the leading-edge suction and rotates the aerodynamic force perpendicular to the undisturbed freestream velocity \cite{Batchelor1967,Grisvard1985}. 
Likewise, resolving a detailed close-encounter event across the core---while implicitly respecting microscopic detailed balance---captures the essential spectral properties of an 
anisotropic Sobolev-type or rigged Hilbert space with respect to bifurcation-induced stretching and folding, retaining the singular phase-space structures that an 
$L^2(\mathcal{M})$ formulation filters away.
Hence, extending $\mathcal{L}$ from $L^2(\mathcal{M})$ to $\Phi_+^\times$ captures the singular folding structures across $\Sigma_{\mathrm{mol}}$ that govern the global physics: it splits the reversible unitary Liouville group into non-mirror forward and backward semigroups on distinct dual spaces, breaking time-reversal spectral symmetry and rendering Loschmidt velocity-reversed states singular and unstable in $\Phi_-^\times \setminus \Phi_+$. Together with the ultrafast transit rate $\Delta_{\mathcal{L}} \sim \tau_{\mathrm{trans}}^{-1}$, this mechanism dynamically selects the forward-decaying relaxation branch ($D_{\mathrm{KL}}(F_t \,\Vert\, F_{\mathrm{rel}, t}) \propto e^{-2\Delta_{\mathcal{L}} t}$) and accounts for an intrinsic macroscopic arrow of time for both kinetic and continuum equations, without invoking the \emph{Stosszahlansatz} or external statistical postulates.

In the dilute gas limit ($r_0 \ll d \ll \ell_{\mathrm{mfp}}$), separating the local in-core transit rate $S_{\mathrm{mol}}$ from the mean collision frequency $\nu_{\mathrm{coll}} \sim (n r_0^3) S_{\mathrm{mol}}$ recovers the Bogoliubov timescale hierarchy $\tau_{\mathrm{trans}} \sim S_{\mathrm{mol}}^{-1} \ll \tau_{\mathrm{mfp}}$. Moreover, decomposing rare multi-body encounters via maximum dynamical information preservation into a symplectic sequence of canonical binary steps ordered by Maupertuis radial turning times---combining binary hodograph rotations with Wigner--Smith spatial shifts marginalized by local spatial homogeneity---preserves a homogeneous binary kinetic balance, closing the first BBGKY equation into the Boltzmann equation and establishing Boltzmann's $H$-theorem from first principles. In dense fluids and solids, conditional macroscopic--microscopic factorization onto the local-equilibrium Gibbs ensemble and biorthogonal Koopman--Liouville expansion yield strictly positive Green--Kubo transport coefficients directly from the spectral gap $\Delta_{\mathcal{L}} \sim S_{\mathrm{dens}} > 0$ and establish the Second Law of Thermodynamics deterministically from reversible Hamiltonian dynamics, while naturally extending to non-Markovian memory regimes far from equilibrium and thermoelastic solids.

%
%

\bigskip

\section*{Acknowledgments}
This theoretical work received no financial support or dedicated funding from the author's institution or external funding 
agencies, and was conducted independently 
within the author's academic affiliation using minimal personal resources already available.

\end{document}